\documentclass[compsoc,conference,a4paper,10pt,times]{IEEEtran}
\usepackage[utf8]{inputenc}
\usepackage{amsthm}
\usepackage{booktabs}
\usepackage{bmpsize}
\usepackage{cite}
\usepackage{colortbl}
\usepackage{csquotes}
\usepackage{enumitem}
\usepackage[colorlinks=true,urlcolor=black]{hyperref}
\usepackage{makecell}
\usepackage{pifont}
\usepackage{stackengine}
\usepackage{tcolorbox}
\usepackage{textcomp}
\usepackage{xcolor}

\newcommand{\runin}[2][]{%
  \par\textit{#2.#1}\enspace
}

\newcommand{\fullcircle}{\ding{108}}
\newcommand{\nocircle}{\ding{109}}

\newcounter{myproperty}
\renewcommand{\themyproperty}{P\arabic{myproperty}}
\newtheoremstyle{propertystyle}
  {6pt}       
  {6pt}       
  {\itshape}  
  {}          
  {\bfseries} 
  {.}         
  {0.5em}     
  {\themyproperty: \thmnote{#3}}
\theoremstyle{propertystyle}
\newtheorem{propertybox}[myproperty]{}

\newcounter{mydefinition}
\theoremstyle{definition}
\newtheorem{definitionbox}[mydefinition]{Definition}

\begin{document}

\title{Self-Sovereignty Is Not Free: A Critical Analysis of\\Trust and Control in Identity Management}

\author{%
    \IEEEauthorblockN{Eric A. Leblanc}
    \IEEEauthorblockA{%
        \textit{Carleton University}\\
        Ottawa, Canada \\
        eleblanc@ccsl.carleton.ca
    }
    \and
    \IEEEauthorblockN{Paul C. van Oorschot}
    \IEEEauthorblockA{%
        \textit{Carleton University}\\
        Ottawa, Canada \\
        paulv@scs.carleton.ca
    }
}

\maketitle

\begin{abstract}
    Since 2016, self-sovereign identity (SSI) has been proposed to provide subjects of identity management (IdM) systems more control over their digital identity. SSI systems involve a subject using a digital wallet to store credentials and self-manage the lifecycle of their personas and identifiers. Existing literature focuses on technically implementing SSI in an ecosystem of decentralized trust and extensive privacy controls, but little attention has been paid to whether this ecosystem is well-suited to the needs of IdM stakeholders. We present a novel framework that models how IdM systems approach trust and control, and position SSI within it. We then examine system design trade-offs of trust and control properties in IdM, and evaluate the use cases most prominently proposed for SSI against these trade-offs. We find that almost all of these use cases are better served by alternative IdM systems that preserve the desired privacy, security, and functional properties while imposing fewer usability and trust decision-making burdens on users.
\end{abstract}

\section{Introduction}

For over a decade, the idea of a \textit{self-sovereign identity} (SSI) has been repeatedly proposed as the next major paradigm in digital identity management (IdM) \cite{tothSelfSovereignDigitalIdentity2019, schardongSelfSovereignIdentitySystematic2022, fathallaSelfSovereignIdentitySecure2026, konstantinidisParadigmShiftUserCentric2026}. SSI systems promise to empower users with greater control over their identity and how identity data is shared with others, while avoiding reliance on the central data stores and often questionable privacy practices of today's major identity providers \cite{tothSelfSovereignDigitalIdentity2019, belchiorSSIBACSelfSovereignIdentity2020}, particularly those that have enabled significant personal data leaks and breaches \cite{zwitterDigitalIdentityBlockchain2020, sedlmeirDigitalIdentitiesVerifiable2021, giannopoulouDigitalIdentityInfrastructures2023, garciaSurveyBlockchainBasedPrivacy2024}. Proponents also argue that a self-sovereign identity system can achieve a more inclusive and persistent digital identity \cite{wangSelfSovereignIdentityGlobalized2020}, improve unlinkability \cite{liuDesignPatternsBlockchainbased2020}, reduce the disclosure of personal data \cite{ferdousSearchSelfSovereignIdentity2019}, and perform IdM more efficiently at scale \cite{zhuIdentityManagementSystems2018}, all while maintaining the confidence of relying parties.

Several architectures and design patterns have been proposed for such a system \cite{muhleSurveyEssentialComponents2018, cuckoCatalogueSelfSovereignIdentity2023, tanSurveyDigitalSovereignty2023}, generally requiring a subject to use a digital wallet to hold, and then present to relying parties, credentials from multiple trusted issuers \cite{babelSelfsovereignIdentityDigital2025, holzmerTaxonomyModernUsercentric2025}. This has translated into several standards and real-world implementations \cite{schummAreWeThere2025}---a promising sign for mainstream adoption. Notably, the European Union is borrowing SSI concepts with its goal of bringing interoperable digital wallets to its 450 million citizens by 2027 \cite{schwalmEIDAS20Challenges2022, babelSelfsovereignIdentityDigital2025}.

Despite this ambition, there are concerns over whether such a subject-centred architecture is suitable for IdM \cite{ishmaevSovereigntyPrivacyEthics2021, giannopoulouDigitalIdentityInfrastructures2023}. Digital wallets have been criticized for their poor usability \cite{satybaldyTaxonomyChallengesSelfSovereign2024,babelSelfsovereignIdentityDigital2025}, and for transferring accountability to nonexpert users \cite{cheesmanSelfSovereigntyRefugeesContested2022, giannopoulouDigitalIdentityInfrastructures2023, kjorvenSafeInclusiveUnsafe2026}. Some have challenged the assumption that decentralized trust is widely desired \cite{weiglSocialConstructionSelfSovereign2022, schummNoMatterDecentralization}, particularly given the questionable value for parties other than the subject \cite{yanBlockchaindrivenDecentralizedIdentity2024, bochniaSelfSovereignIdentityOrganizations2024}. The architectural complexity of SSI is also generally seen as a significant obstacle for adoption \cite{kudraDigitalIdentityWallets2025, laatikainenSelfsovereignIdentityAdoption2025}. We argue that these concerns warrant a deeper look at the need for decentralization and extensive privacy controls in IdM.

In this work, we explore how the idealistic privacy and security goals of SSI require IdM system designers to compromise or forego several desirable properties of alternative approaches: greater usability, a stronger posture against targeted attacks, simpler trust decisions for relying parties, and the ability to restrict the use of pseudonyms. We present these as trade-offs in IdM that, to our knowledge, have not yet been systematically evaluated.

We aim to evaluate these trade-offs in the context of the most prominent use cases proposed in literature for SSI. With this in mind, we propose a novel framework to model trust and control properties in IdM systems. As SSI is seen as ambiguous \cite{ferdousSearchSelfSovereignIdentity2019, schummAreWeThere2025, richterSelfsovereignIdentityConceptual2026}, broadly scoped \cite{sedlmeirDigitalIdentitiesVerifiable2021, cheesmanSelfSovereigntyRefugeesContested2022} and rooted in abstract goals \cite{kibarogluSelfSovereignDigital2020, weiglSocialConstructionSelfSovereign2022, giannopoulouDigitalIdentityInfrastructures2023}, we use this framework to clearly define an SSI system in terms of intended IdM stakeholders, trust communities, and system functionalities. This enables a weighing of SSI against its IdM alternatives, to clarify in which contexts SSI systems are most appropriate.

We then apply this framework to 15 use cases for SSI, including web authentication, healthcare, education, telecom, and supply chain management. We assess whether alternative IdM systems are better suited than SSI for each context. Ultimately, we find that the choice to use SSI is difficult to justify in almost all cases, as alternative systems generally deliver the desired privacy, security, and functional properties while imposing fewer usability and trust decision-making burdens on users.

Our main contributions are as follows:

\begin{itemize}
    \item We propose a novel framework that models trust and control properties of IdM systems, enabling their comparison.
    \item Based on this framework, we give an unambiguous definition for SSI systems and the required properties.
    \item We use the framework to evaluate 15 of the most prominent use cases for SSI in the literature against alternative IdM models. We find only 3 where SSI's burdens on users can be reasonably justified.
\end{itemize}

\noindent We also discuss the trade-offs involved in selecting an SSI system to address a specific IdM use case, and critical privacy and security considerations that must be taken into account before doing so.

\section{Background} \label{sec:background}

We first clarify some terminology relating to identity and its management, as meanings will often differ depending on the discipline and context \cite{fearon1999identity}.

We model an identity as a dynamic set of name-value pairs, or \textit{attributes}, which describe an entity at a fixed point in time. As these sets of attributes will be defined entirely within a digital system, we assume they contain only the attributes that the system is designed to store (i.e., from a well-defined set of possible names and values). Although some authors refer to this as digital identity \cite{pfitzmannTerminologyTalkingPrivacy2010, giannopoulouDigitalIdentityInfrastructures2023}, we use the term \textit{persona} in this work.

When referring to an entity, we may call it the \textit{subject}. If a specific name for the subject is helpful or necessary, an associated \textit{identifier}, which is a label for their persona, is typically used. Identifiers uniquely specify a persona within a given (or implied) namespace. Multiple identifiers for that persona may exist simultaneously, which are called \textit{pseudonyms} \cite{campDigitalIdentity2004, pfitzmannTerminologyTalkingPrivacy2010}. When the subject's identifier is unknown or not relevant, we may refer to the entity instead as the \textit{principal}.

\textit{Identification} is the act of asserting or associating an identifier with a principal. If the principal is the entity making an assertion, we refer to the principal as a \textit{claimant}, and the verifying entity a \textit{verifier}. Identifying the principal is often a first step towards granting access to data or services that require \textit{authorization} (or \textit{access control}); however, access can also be granted based on a set of specific attributes about a principal---for example, when age verification is enforced to access an adults-only space. This distinction motivates the idea of \textit{minimal disclosure}, or disclosing the minimum necessary information, to protect the principal's privacy \cite{bauerMinimalInformationDisclosure2008}.

When a principal asserts an identifier to a verifier, the latter may require assurance before granting access. We define \textit{authentication} as a process by which a verifier gains confidence that a claimant is the underlying entity associated with an asserted identifier \cite{campDigitalIdentity2004}. This typically involves the claimant disclosing \textit{authentication evidence}, which enables the verifier to corroborate the claimant's association to the identifier.

A common way for a claimant to present authentication evidence to a verifier (or enable its verification) involves use of a \textit{credential}, which is a set of one or more \textit{attribute claims} associated with a specific identifier. An attribute claim is an assertion (often made by a trusted third party) that a specific identity attribute, associated with the subject identifier, is valid. Credentials may additionally include claims to nonauthenticating attributes. One example of this in the real world is a photo identification card, which contains not only a photo associated with a subject identifier to serve as authentication evidence, but also the subject's date of birth for age verification.

\subsection{Identity Management Systems} \label{sec:background-idms}

A requirement for trust between parties in digital transactions drives a need for reliable authentication mechanisms before two parties agree to transact \cite{gefenManagingUserTrust2003, windleyDigitalIdentityUnmasking2005, blueReviewIdentityIdentification2018}. This motivates \textit{identity management} (IdM), which is a set of procedures and mechanisms that aim to provide parties of digital transactions a trustworthy technological foundation for persona-related operations. IdM also includes the issuance, use, and management of credentials. Therefore, an IdM system helps manage the life cycle of personas and credentials within its scope \cite{bertinoIdentityManagementConcepts2010}.

IdM systems typically involve three stakeholders \cite{bertinoIdentityManagementConcepts2010}: the persona's subject; the \textit{identity provider} (IdP), which creates and maintains a persona, its associated identifiers, and credentials for the subject; and the \textit{relying party} (RP), which provides a service that requires identification of subjects, and often some attributes of those subjects.

\subsubsection{Life Cycle of Personas and Credentials} \label{sec:background-idms-lifecycle}

\begin{figure*}[ht]
    \centering
    \includegraphics[width=0.95\textwidth]{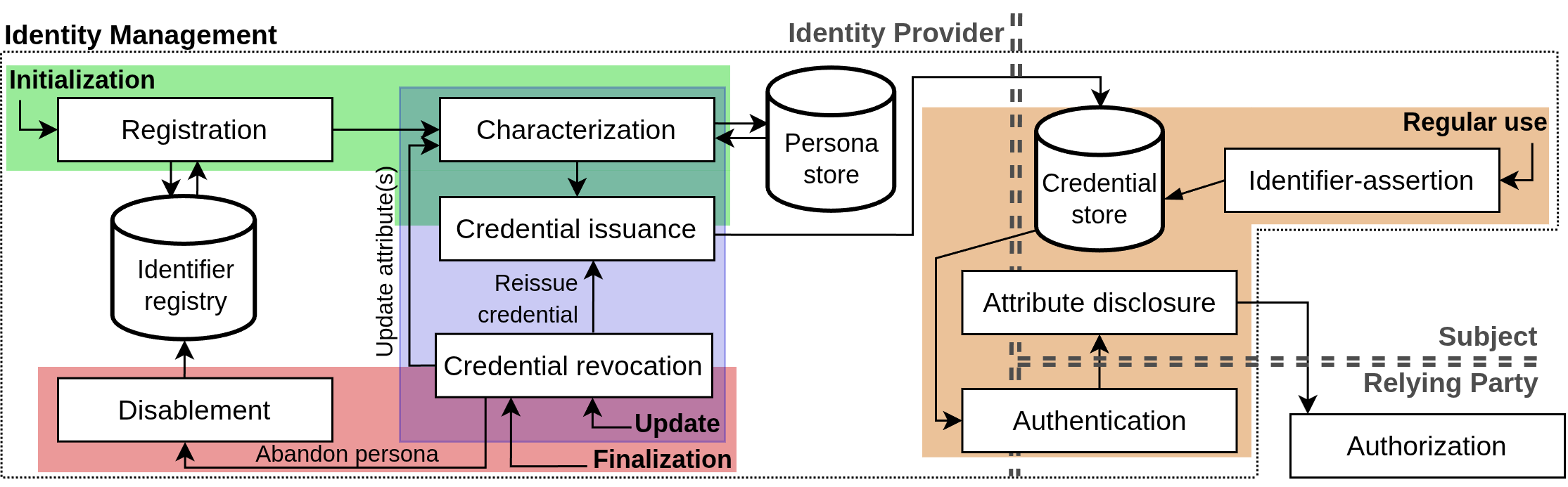}
    \caption{Life cycle of a persona and its associated credentials within a generic identity management system. White boxes represent procedures; solid arrows indicate the flow of resulting data. Dashed lines separate subject, identity provider, and relying party responsibilities. Depending on the specific architecture (Section \ref{sec:background-idms-archs}), the stakeholders responsible may differ for a procedure, as represented by its box overlapping the dashed line between them. Authorization is considered out osf scope for identity management, thus its box is outside the main model.}
    \label{fig:idm-lifecycle}
\end{figure*}

We define four stages in the life cycle of a persona and its associated credentials: \textit{initialization}, \textit{regular use}, \textit{update}, and \textit{finalization}. Fig. \ref{fig:idm-lifecycle} illustrates these stages, and the procedures that comprise them.

In the initialization stage, a persona is created in a \textit{registration} procedure, in which a new identifier entry is created and associated with the new persona. Identifiers are recorded in an \textit{identifier registry}, which also defines a specific namespace for identifiers. An identifier registry is operated by an entity we call a \textit{registrar}, responsible for the integrity of its records and validating new entries according to its defined schema. Importantly, any new identifier is ensured by the registrar to be unique within the registry's namespace.

A \textit{characterization} procedure often happens concurrently with registration. This initializes attribute values for the persona, specifying the system's representation of its underlying entity. This procedure may be repeated as the IdP learns and records new information about the subject.

The last procedure in the initialization stage is \textit{credential issuance}, in which an \textit{issuer} creates a credential for an underlying entity, and makes it available to other parties, and particularly the subject.

The persona then enters its regular use stage, enabling the represented subject to transact with RPs. Usage begins with an \textit{identifier-assertion} procedure, in which the subject asserts its association with an identifier to an RP.

The RP may then pursue additional confidence that this association is valid through an \textit{authentication} mechanism. Authentication may be completed directly between the subject and the RP (through the presentation and verification of an issued credential), or indirectly between the subject and the IdP, after which the result is communicated to the RP.

The final procedure in the regular use stage is \textit{attribute disclosure}, in which an RP is presented with zero or more selected attribute claims related to a persona associated with the subject identifier.

In discussing IdM systems, many authors also define a process around \textit{authorization}, in which an RP grants access to data or services to a subject. We view authorization procedures as relevant to, but separate from, IdM.\footnote{Authorization logic varies from one application to the next, making it challenging to capture within a generalized IdM system.}

The update stage is initiated by the IdP when an attribute needs updating, or when a credential needs to be re-issued. A \textit{credential revocation} procedure first occurs, in which the issuer invalidates the credential. The IdP may then initiate the characterization and credential issuance procedures for new credentials.

The last stage is finalization, which describes procedures that prevent a persona from further participating in transactions that require authentication. This begins with the revocation of any active credentials, and then proceeds to a \textit{disablement} procedure, in which the registrar marks an identifier as invalid for future use.

\subsubsection{Existing IdM Architectures} \label{sec:background-idms-archs}

\begin{figure}
    \centering
    \includegraphics[width=1\linewidth]{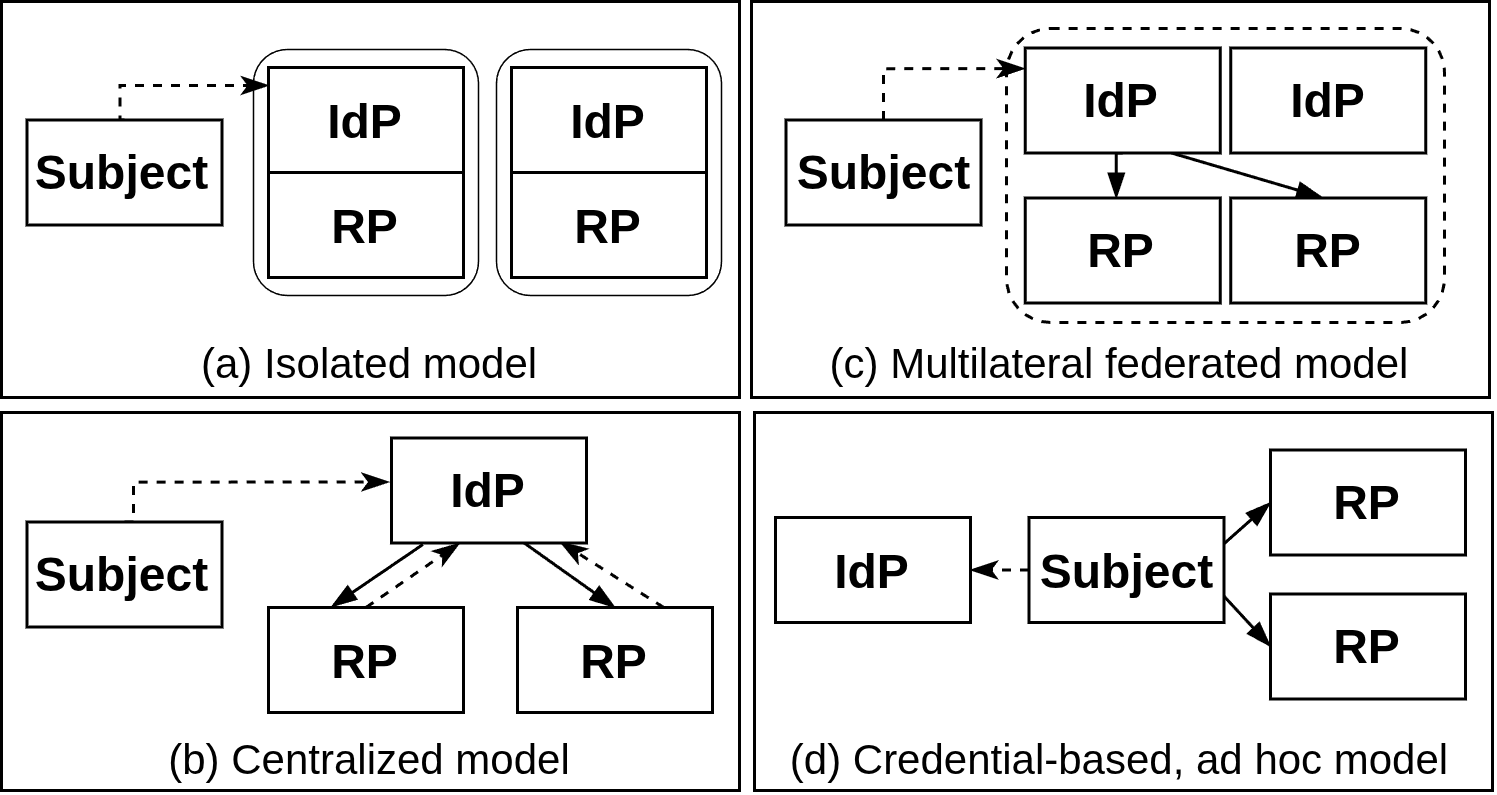}
    \caption{Four IdM architectures illustrating stakeholders performing attribute disclosure for a subject identifier. A solid arrow indicates flow of data; a dashed arrow or container indicates a trust relationship. If the architecture supports reusing the identifier with multiple RPs, a solid arrow points to a second RP.}
    \label{fig:idm-lifecycle-models}
\end{figure}

As IdM systems grew to support more subjects and greater interoperability with RPs, new architectures have emerged aiming to address increasingly complex trust requirements \cite{josangTrustRequirementsIdentity2005}. In this section, we describe how IdM architectures have evolved. Fig. \ref{fig:idm-lifecycle-models} provides a visualization of IdM stakeholders and the trust communities formed in four modelled architectures.

The traditional architecture for IdM is the \textit{isolated model}. Here, each RP implements its own IdM system, effectively acting as a dedicated (single-service) IdP. Personas under this model are known only within the context of the service provided by the RP, and subject identifiers are not recognized across RPs \cite{aboukadriMachineLearningIdentity2024}. For distinct services, a subject must create distinct personas, which duplicates registration effort \cite{malerVennIdentityOptions2008, sedlmeirDigitalIdentitiesVerifiable2021}. Nevertheless, this model does not require the RP to rely on a third-party IdP.

In the \textit{centralized model} of IdM, the IdP and RP are distinct entities. This allows multiple RPs to share the management infrastructure of a single IdP \cite{bertinoIdentityManagementConcepts2010}. Subjects also benefit from maintaining credentials for fewer personas \cite{aboukadriMachineLearningIdentity2024}. However, centralized IdM requires an IdP that all RPs trust to correctly perform IdM procedures, and that all subjects trust to securely store and protect their persona attributes. The result is a single point of failure for critical IdM operations \cite{kormannRisksPassportSingle2000, wangSelfSovereignIdentityGlobalized2020}. Large IdPs in particular are valuable targets for attackers, since they create a high concentration of sensitive data \cite{kormannRisksPassportSingle2000, garciaSurveyBlockchainBasedPrivacy2024}. Examples of the centralized model are Kerberos \cite{neumanKerberosAuthenticationService1994}, Microsoft's .NET Passport \cite{oppligerMicrosoftNETPassport2004}, and national identification schemes \cite{tothSelfSovereignDigitalIdentity2019}.

The \textit{federated model} of IdM enables RPs to recognize personas and identifiers specified by any IdP within a federation, which is formed by a trust agreement on standards, technologies, and governance around IdM. This enables the subject some choice in selecting an IdP to manage their persona \cite{malerVennIdentityOptions2008, aboukadriMachineLearningIdentity2024}. A federation can be \textit{bilateral}, defined by an RP establishing trust agreements for each IdP it supports, or \textit{multilateral}, defined by an RP agreeing to one trust agreement---facilitated by a central, coordinating authority---to support any IdP that has also agreed \cite{alacaComparativeAnalysisFramework2020, temoshokDigitalIdentityGuidelines2025a}. The federated model fails to fully address data concentration risks, as large IdPs (prominent in bilateral federations \cite{vapenLookThirdPartyIdentity2016}) remain attractive targets. In systems where the IdP learns the identity of the RP during the regular use stage, the IdP can track a subject's interactions with federation members \cite{zuboffBigOtherSurveillance2015, babelSelfsovereignIdentityDigital2025}. As with the other approaches to IdM so far, subjects are generally unable to transfer their personas from one system to another \cite{kuebler-wachendorffRightDataPortability2021, babelSelfsovereignIdentityDigital2025}. OpenID Connect (OIDC) \cite{sakimuraOpenIDConnectCore2023} is an example of bilateral federated IdM; OpenID Federation \cite{hedbergOpenIDFederation2026} extends OIDC to support multilateral federations.

Many authors focus on \textit{user-centric identity} in IdM \cite{eapEnablingUserControl2007, caoSurveyIdentityManagement2010, carreteroFederatedIdentityArchitecture2018}, but this term is broad and inconsistently defined. We instead define \textit{user-disclosed identity}, which enables subjects to present attribute claims to RPs themselves using long-lived credentials issued by the IdP. User-disclosed identity systems typically define fine-grained attribute claims to minimize the scope of information presented \cite{bhargav-spantzelUserCentricityTaxonomy2006}. Although user-disclosed identity is often seen as an IdM architecture, its functionality can be implemented in a variety of IdM systems \cite{habibaCloudIdentityManagement2014}; we discuss further in Section \ref{sec:definition-paradigm}. Examples of user-disclosed identity systems are Windows CardSpace \cite{nandaTechnicalReferenceInformation2006} and PRIME \cite{camenischPrivacyIdentityManagement2005}.

The last IdM architecture we define is an \textit{ad hoc model}. Here, RPs agree to recognize personas and identifiers only on the basis of interoperability standards, and not a particular trust structure \cite{malerVennIdentityOptions2008, kubachSelfsovereignDecentralizedIdentity2020}. Identifiers are defined hierarchically, with their namespace delineated by the unique name of a resource the IdP controls \cite{eapEnablingUserControl2007}. At internet-scale, this is only suitable for RPs operating low-value accounts that do not require assurance in presented claims \cite{alacaComparativeAnalysisFramework2020}; however, the ad hoc model creates an IdM environment in which subjects may host their own IdPs, or \textit{personal IdPs} \cite{eapEnablingUserControl2007}. Examples of ad hoc IdM systems are OpenID 2.0 \cite{recordonOpenID20Platform2006} and Mozilla Persona \cite{hansonFederatedBrowserBasedIdentity2011}.

\section{Modelling Self-Sovereignty in IdM} \label{sec:definition}

By the end of 2016, there were a few attempts at defining a subject's ``self-sovereignty'' in the context of digital identity. Many authors refer specifically to Allen's \cite{allenPathSelfSovereignIdentity2016} writings when conceptualizing the idea \cite{schummAreWeThere2025}, which took issue with the concentration and correlation of user data by organizations, and that these same entities provide the basis for digital identification; however, he stopped short of defining \textit{self-sovereign identity}, musing instead on a wishlist of characteristics for the concept.

Later works would refine the call for a self-sovereign IdM system, and incorporate many other goals around security, privacy, usability, and adoptability of the ecosystem \cite{cuckoClassificationSelfSovereignIdentity2022, holzmerTaxonomyModernUsercentric2025}. But as these specified goals evolved since 2016, any definition of SSI relying on them would evolve as well. Over a decade later, it remains challenging to determine precisely which idea researchers and practitioners are discussing \cite{weiglSocialConstructionSelfSovereign2022, cuckoClassificationSelfSovereignIdentity2022}, as many authors continue to describe SSI vaguely in this way \cite{kibarogluSelfSovereignDigital2020, weiglSocialConstructionSelfSovereign2022, giannopoulouDigitalIdentityInfrastructures2023}.

A few authors have attempted to define SSI with more rigour, approaching this with formal modelling \cite{ferdousSearchSelfSovereignIdentity2019}, from a legal perspective \cite{naikSelfSovereignIdentityReally2022}, or by outlining technical building blocks and governance mechanisms \cite{yildizInteroperableSelfSovereignIdentities2023, richterSelfsovereignIdentityConceptual2026}. Čučko, Keršič, and Turkanović \cite{cuckoCatalogueSelfSovereignIdentity2023} provide the clearest definition, defining SSI as ``a decentralised, [user-disclosed] approach to digital identity management that enables the actions of identification, authentication, and authorisation, without the need for external intermediaries responsible for identity provisioning and management''; but some concepts used in this definition, such as ``decentralised'' and ``external intermediaries'', are left unclarified.

In our view, the literature lacks a useful definition for an SSI system: one which defines its functionality, captures the aspired outcomes attributed to it by proponents, and clearly differentiates it from other systems.

In order to weigh SSI against its alternatives, we build on our description of IdM to construct a framework that models trust and control properties of IdM systems. This framework will enable a comparison of intended stakeholder roles, trust communities, and functionalities of different IdM systems, which we later use to clarify trade-offs (Section \ref{sec:justification}). We then aim to propose a definition for SSI that serves to evaluate IdM systems claiming to be ``self-sovereign''.

\subsection{Required Properties of SSI} \label{sec:definition-characteristics}

Although ambiguously defined, SSI has a long history of academic discourse. In this section, we argue that the literature does, holistically, converge on specific core ideas: a subject's control over persona attributes and identifiers; representing the subject in a way meaningful to them; an architecture enabling the use of a digital wallet; and open standards for algorithms and data models. We define self-sovereign identity based on these \textit{required properties}, developed by simplifying and categorizing its many desired system characteristics.

\subsubsection{Characteristics} \label{sec:definition-characteristics-heuristics}

We now aggregate and summarize the aspired characteristics for an SSI system, originating from both academic and nonacademic sources. Our literature survey identified 9 such prominent sources \cite{allenPathSelfSovereignIdentity2016, windleyInternetIdentity2016, stokkinkDeploymentBlockchainBasedSelfSovereign2018, tothSelfSovereignDigitalIdentity2019, ferdousSearchSelfSovereignIdentity2019, sovrinfoundationPrinciplesSSIV32022, cuckoClassificationSelfSovereignIdentity2022, sedlmeirTransitionPathwaysDesign2022, holzmerTaxonomyModernUsercentric2025}, which are included in our work.

Two of these sources themselves aggregate and combine characteristics from among the other works: Čučko, Bećirović, Kamišalić, Mrdović, and Turkanović \cite{cuckoClassificationSelfSovereignIdentity2022}, evaluated five lists \cite{allenPathSelfSovereignIdentity2016, sovrinfoundationPrinciplesSSIV32022, stokkinkDeploymentBlockchainBasedSelfSovereign2018, tothSelfSovereignDigitalIdentity2019, ferdousSearchSelfSovereignIdentity2019}; Hölzmer, Sedlmeir, and Imeri \cite{holzmerTaxonomyModernUsercentric2025} considered one additional list \cite{sedlmeirTransitionPathwaysDesign2022}. We focus mainly on the contribution of these two papers as they synthesize multiple perspectives. Where characteristics across these papers overlap in name or content, we favour the description that best captures the originating author's intent. One list from our nine \cite{windleyInternetIdentity2016} was not included in either work; we add one distinguished characteristic from it (C15 below) to our aggregate list. This results in 22 distinct characteristics.

For each, we provide a description (C1--C22) in Table \ref{tab:heuristics}, which summarizes the intentions of the original and synthesizing authors. We do not aim to clarify definitions on behalf of these authors, nor capture every detail. This extensive list is discussed in Appendix \ref{extra:heuristics}.

\begingroup
\def\arraystretch{1}
\begin{table*}
    \caption{Summary of SSI characteristics and originating authors.}
    \begin{tabular}{cp{0.1\textwidth}cl}
        \toprule
        & \textbf{Name} & \textbf{Source} & \textbf{Description} \\
        \midrule
        \textbf{C1} & Existence & \cite{allenPathSelfSovereignIdentity2016} & Entities must be afforded the independence to meaningfully represent themselves within the system. \\
        \textbf{C2} & Representation & \cite{sovrinfoundationPrinciplesSSIV32022} & The system must be capable of representing the attributes of both human and nonhuman entities. \\
        \textbf{C3} & Persistence & \cite{allenPathSelfSovereignIdentity2016} & Identities must exist for as long as its owner requires it. \\
        \textbf{C4} & Protection & \cite{allenPathSelfSovereignIdentity2016} & The system ensures users can assert rights relating to data protection and liability. \\
        \textbf{C5} & Control & \cite{allenPathSelfSovereignIdentity2016} & An identity owner must have custody of its identity, and control how its information is shared. \\
        \textbf{C6} & Single Source & \cite{ferdousSearchSelfSovereignIdentity2019} & Identity owners are the authoritative source for transactions relating to their identity. \\
        \textbf{C7} & Minimization & \cite{allenPathSelfSovereignIdentity2016} & Identity owners must be able to disclose only the necessary information for a transaction. \\
        \textbf{C8} & Verifiability & \cite{sovrinfoundationPrinciplesSSIV32022} & Identity owners must be able to prove their identity reliably to verifiers. \\
        \textbf{C9} & Usability & \cite{tothSelfSovereignDigitalIdentity2019} & Relevant user interfaces support consistent and intuitive identity management workflows. \\
        \textbf{C10} & Consent & \cite{allenPathSelfSovereignIdentity2016} & Any transaction involving an identity requires the explicit consent of its owner. \\
        \textbf{C11} & Access & \cite{allenPathSelfSovereignIdentity2016} & An identity owner always has unrestricted access to their identity claims. \\
        \textbf{C12} & Recoverability & \cite{cuckoClassificationSelfSovereignIdentity2022} & The identity owner is able to regain access to their identity if control is lost. \\
        \textbf{C13} & Autonomy & \cite{ferdousSearchSelfSovereignIdentity2019} & Identity owners must be able to manage their identities independently from third parties. \\
        \textbf{C14} & Portability & \cite{allenPathSelfSovereignIdentity2016} & Identity data may be transferred to a different system. \\
        \textbf{C15} & Heterarchical & \cite{windleyInternetIdentity2016} & Entities are treated as equals within the system. \\
        \textbf{C16} & Standard & \cite{ferdousSearchSelfSovereignIdentity2019} & The system is based on publicly available standards. \\
        \textbf{C17} & Interoperability & \cite{allenPathSelfSovereignIdentity2016} & Identities within the system are available for use outside of its domain. \\
        \textbf{C18} & Compatibility & \cite{cuckoClassificationSelfSovereignIdentity2022} & The system should be compatible with legacy identity systems. \\
        \textbf{C19} & Transparency & \cite{allenPathSelfSovereignIdentity2016} & The functionality and governance of the system is scrutable by any interested party. \\
        \textbf{C20} & Reliability & \cite{sedlmeirTransitionPathwaysDesign2022} & Trust anchors are available to help verifiers determine dependable issuers. \\
        \textbf{C21} & Security & \cite{tothSelfSovereignDigitalIdentity2019} & Identities are authenticated, and protected from tampering and counterfeiting. \\
        \textbf{C22} & Cost & \cite{ferdousSearchSelfSovereignIdentity2019} & The cost to maintain an identity must be minimized. \\
        \bottomrule
    \end{tabular}
    \label{tab:heuristics}
\end{table*}
\endgroup

\subsubsection{Categorization} \label{sec:definition-characteristics-classifications}

To capture the important elements specific to SSI systems, we derive several categories from characteristics C1--C22, which we then define as our five required properties of SSI, summarized in Table \ref{tab:fundamental-characteristics}. Our aim is that previous descriptions of SSI in the literature can be unambiguously traced to one or more of these properties. We now present and briefly justify these as P1--P5, which in our view represent the essential qualities of SSI within IdM.

\begin{propertybox}[Autonomous administration of personas]
\label{prop:administrate-personas}
    The composition of a persona, and any issued credentials associated to it, are directly controlled by the subject that it represents, or by an agent that the subject authorizes to do so on its behalf.
\end{propertybox}

This is derived from the Control (C5) characteristic. Many authors refer to SSI primarily as a way for individuals to self-manage their personas and associated credentials \cite{liuDesignPatternsBlockchainbased2020, ishmaevSovereigntyPrivacyEthics2021, weiglSocialConstructionSelfSovereign2022}, and without restriction \cite{ferdousSearchSelfSovereignIdentity2019}; Wang and De Filippi \cite{wangSelfSovereignIdentityGlobalized2020} also allow for them to authorize third-party agents.

\begin{propertybox}[Independent registration of identifiers]
\label{prop:independent-registration}
    A subject is always free to register (and enable others to recognize) a previously unregistered identifier, and bind it to itself. The registration is validated by other parties according to some predefined set of rules.
\end{propertybox}

This is derived from the Existence (C1) and Autonomy (C13) characteristics. Authors often associate SSI with an inherent right to an identity \cite{tothSelfSovereignDigitalIdentity2019, benchayagansSelfsovereignIdentitiesFighting2020} that is multifaceted \cite{ferdousSearchSelfSovereignIdentity2019, wangSelfSovereignIdentityGlobalized2020}, and ``cannot be taken away'' \cite{tobinInevitableRiseSelfSovereign2017, dunphyFirstLookIdentity2018, wagnerSelfSovereignIdentityPosition2018, schummAreWeThere2025}. A rules-based registration procedure, exemplified by the oft-implied use of blockchain in SSI, avoids a single, authoritative registrar that risks violating this right \cite{muhleSurveyEssentialComponents2018}.

\begin{propertybox}[Selective disclosure of attributes]
\label{prop:selective-disclosure}
    The holder of a persona can select which subset of its attribute claims to disclose to a verifier. This may include withholding the identifier associated with the claims.
\end{propertybox}

This is derived from the Minimization (C7) characteristic. Several authors view a subject's selective disclosure of persona attributes to RPs as crucial to SSI \cite{ferdousSearchSelfSovereignIdentity2019, wangSelfSovereignIdentityGlobalized2020, soltaniSurveySelfSovereignIdentity2021, smethurstDigitalIdentityWallets2023}. Some specifically refer to \textit{minimal} disclosure \cite{ishmaevSovereigntyPrivacyEthics2021, matteiSelfSovereignIdentityModel2024}, but we avoid implying this, as building reputation for a subject's identifier may require disclosing more information than needed for any specific transaction \cite{pfitzmannTerminologyTalkingPrivacy2010}.

\begin{propertybox}[Indirectly trusted attributes]
\label{prop:indirect-trust}
    Trust in the validity of a persona's attributes is derived from attribute claims in credentials by trusted issuers, with verifiable provenance. Credentials are obtained from issuers, and then disclosed to relying parties, by the holder of the persona.
\end{propertybox}

This is derived from the Reliability (C20) characteristic, and captures the primary trust framework for SSI. Many authors refer to the exchange of credentials as a fundamental shift from other IdM models \cite{muhleSurveyEssentialComponents2018, krulSoKTrustingSelfSovereign2024, bieleSupportingTrustDecisions2025, richterSelfsovereignIdentityConceptual2026}; specifically, the subject is now concerned with providing verifiable claims to RPs, rather than having to repeatedly verify their attributes with those RPs \cite{derSelfsovereignIdentityOpportunities2017}.

\begin{propertybox}[Public and standardized design]
\label{prop:open-design}
    The system relies on openly available and standardized programming interfaces, data structures, and protocols for identity management procedures.
\end{propertybox}

This is derived from the Standard (C16) and Interoperability (C17) characteristics, and describes a critical requirement for a system that aims to ensure portability and interoperability \cite{satybaldySelfSovereignIdentitySystems2020, odonnellDigitalWalletsDigital2021, fathallaSelfSovereignIdentitySecure2026}: opaque functionality implies costly reverse engineering, and discourages the development of alternative, compatible systems.

\begingroup
\def\arraystretch{1.3}
\begin{table}
    \centering
    \caption{Required properties of self-sovereign identity. Primary source characteristics are in bold.}
    \begin{tabular}{@{}p{0.60\linewidth}@{\hskip5pt}p{0.37\linewidth}@{}}
        \toprule
        \ref{prop:administrate-personas}: Autonomous administration of personas & C3, C4, \textbf{C5}, C6, C9, C10, C11, C12, C13, C14 \\
        \ref{prop:independent-registration}: Independent registration of identifiers & \textbf{C1}, C2, \textbf{C13}, C22 \\
        \ref{prop:selective-disclosure}: Selective disclosure of attributes & \textbf{C7} \\
        \ref{prop:indirect-trust}: Indirectly trusted attributes & C8, \textbf{C20} \\
        \ref{prop:open-design}: Public and standardized design & C14, C15, \textbf{C16}, \textbf{C17}, C18, C19, C22 \\
        \bottomrule
    \end{tabular}
    \label{tab:fundamental-characteristics}
\end{table}
\endgroup

\subsection{Distinguishing Self-Sovereign Identity} \label{sec:definition-paradigm}

Using P1--P5 as a concrete set of the properties defining self-sovereign identity, we now investigate how SSI differs from other approaches to IdM, which will enable our comparison of each approach in Section \ref{sec:justification}. As SSI mainly focuses on decentralized trust and extensive privacy controls, we systematize differences by proposing a framework of \textit{trust models} and \textit{control models} in IdM.

\subsubsection{Existing IdM Paradigms} \label{sec:definition-paradigm-background}

Authors declaring SSI as a new ``paradigm'' of IdM vary in their rationale. Although this term is sometimes used casually in SSI literature, several authors \cite{eapEnablingUserControl2007, caoSurveyIdentityManagement2010, carreteroFederatedIdentityArchitecture2018} have outlined existing paradigms separate from the four IdM architectures in Fig. \ref{fig:idm-lifecycle-models}, and these appear to describe a subject's available controls within IdM. We first discuss these paradigms to inform our framework.

The first paradigm describes IdM dedicated to a single application domain which we call \textit{provider-administered} (often \textit{network-centric} or \textit{domain-centric} in literature). It describes a system in which an IdP has exclusive control over all IdM procedures (Fig. \ref{fig:idm-lifecycle}), except identifier-assertion. Authors describing this paradigm focus on the lack of a subject's control over attribute disclosure.

A similar paradigm discussed in literature is \textit{service-centric}, in which subjects can additionally authorize other parties to access application resources. As these first two paradigms differ only in their approach to authorization, which we view as outside of IdM, the service-centric paradigm is not meaningful for our framework.

A third paradigm frequently discussed is what we defined as \textit{user-disclosed identity} in Section \ref{sec:background-idms-archs}. This differs from the previous two in that it makes the subject responsible for the attribute disclosure procedure.

From this view, the provider-administered paradigm illustrates a baseline where the subject is afforded no meaningful influence over IdM procedures; it then gains some control over access delegation in service-centric, and full control over attribute disclosure in user-disclosed.

\begin{figure}
    \centering
    \includegraphics[width=1\linewidth]{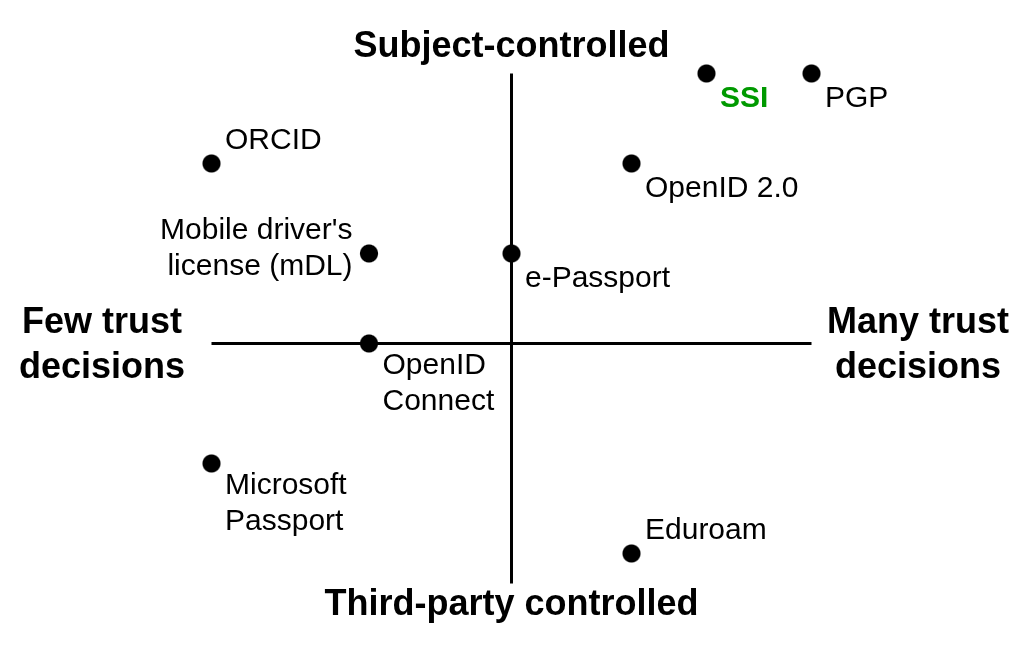}
    \caption{Conceptual illustration of IdM systems based on control and trust criteria. One axis represents the level of control given to subjects over IdM procedures. The other represents the number of trust decisions imposed on RPs. Examples chosen to illustrate a wide range of designs.}
    \label{fig:trust-vs-control}
\end{figure}

This simplification clarifies how paradigms relate to IdM architectures: while architectures define stakeholders and the trust communities they form, paradigms focus on the responsibilities of each stakeholder in the IdM system. We argue that these allow for two complementary perspectives---a point also noted by Habiba, Masood, Shibli, and Niazi \cite{habibaCloudIdentityManagement2014}---and that current IdM systems express significant diversity in how they embody the two. Fig. \ref{fig:trust-vs-control} illustrates this by comparing the number of trust decisions imposed on RPs to the degree of control subjects have over IdM procedures in existing IdM systems.

We claim that this view can inform a unified framework for IdM system classification, which systematizes our required properties of SSI. To reflect this, we rename architectures of IdM to \textit{trust models}. We also rename paradigms of IdM to \textit{control models}: these now describe a degree of subject responsibility over IdM procedures. A \textit{system arrangement} will mean a specific configuration of a trust model and a control model for an IdM system.

\subsubsection{IdM Control Models} \label{sec:definition-paradigm-uci}

We now outline how IdM systems place subjects in control of IdM procedures, and formalize these differences with four control models.

We first adopt two models referenced in Section \ref{sec:definition-paradigm-background}: (1) \textit{provider-administered}, which assigns subjects no responsibility over IdM procedures; and (2) \textit{user-disclosed}, which assigns them responsibility for the attribute disclosure procedure. SSI incorporates the second (\ref{prop:selective-disclosure}), but additionally provides control over the characterization of personas (\ref{prop:administrate-personas}) and registration of subject identifiers (\ref{prop:independent-registration}). To clarify where these two additional controls should sit in our framework, we will trace a throughline from user-disclosed systems to those described as ``self-sovereign''.

As an early example of a user-disclosed IdM system, PRIME \cite{camenischPrivacyIdentityManagement2005} relied on what it called \textit{private credentials} to achieve selective disclosure. This allows a subject to disclose attribute claims while hiding the associated identifier, and is designed as such to avoid \textit{linkability}: linking multiple uses of a credential across contexts. The initial motivation was to encourage the use of attribute-based access control whenever possible, with pseudonyms enabling continuity across transactions only if necessary, but PRIME would later use these credentials to also support multiple distinct personas per subject \cite{sommerPRIMEArchitectureV32008}.

I Reveal My Attributes (IRMA) \cite{alparCredentialDesignAttributeBased2013} followed a similar pattern, adapting private credentials to smart cards, and later consolidating into an open-source mobile application \cite{Yivi2026, vandijckElectronicIdentityServices2020}. Subjects also had access to a smart card management tool, allowing them to curate their personas from available credentials. Although IRMA lacked independent registration of pseudonyms (\ref{prop:independent-registration}), it satisfied our other four required properties of SSI, and its technical similarity to SSI has been recognized by others \cite{vanbokkemSelfSovereignIdentitySolutions2019, nautaSelfSovereignIdentityComparison2019, matteiSelfSovereignIdentityModel2024}.

We suggest that this similarity arises from how SSI, IRMA, and PRIME enable subjects to control the characterization of their personas, and captures a critical nuance of these systems: rather than subjects asserting their own attributes, the intention is for them to \textit{compose} personas from attributes certified by trusted third parties. We define the \textit{user-composed} model to specifically reflect this control over the characterization procedure of IdM:

\begin{definitionbox}
\label{def:user-composed}
    The \textit{user-composed} control model of IdM assigns to a subject responsibility over the composition and disclosure of collected attribute claims for a persona.
\end{definitionbox}

Combining selective disclosure of attributes (\ref{prop:selective-disclosure}) and autonomous administration of personas (\ref{prop:administrate-personas}) in this way reflects how PRIME-like systems serve as a stepping stone between user-disclosed systems and SSI. We can then complete our view of control in SSI by defining the \textit{user-administered} model, which reflects the additional intention for a subject's control over the identifier lifecycle (\ref{prop:independent-registration}):

\begin{definitionbox}
\label{def:user-administered}
    The \textit{user-administered} control model of IdM assigns to a subject responsibility over the composition and disclosure of collected attribute claims for a persona, and over registration (and disablement) of its associated identifiers.
\end{definitionbox}

Table \ref{tab:responsibilities} illustrates the distinction in IdM responsibilities between each control model discussed thus far.\footnote{We do not intend to cover all possible control models here; some IdM systems may assign responsibilities differently.} We see a clear pattern: each control model to the right adds to the subject's responsibilities.

\begin{table}
    \centering
    \caption{Stakeholder controlling IdM procedures in each control model. These control models are hierarchical; a cell with $\leftarrow$ inherits the value from the cell to its left.}
    \begin{tabular}{p{0.29\linewidth}p{0.115\linewidth}p{0.115\linewidth}p{0.115\linewidth}p{0.115\linewidth}}
        \toprule
        & \multicolumn{4}{c}{Control model of IdM} \\
        \cmidrule[\lightrulewidth]{2-5}
        $\big\downarrow$ Procedure & \textbf{Provider-administ.} & \textbf{User-disclosed} & \textbf{User-composed} & \textbf{User-administ.} \\
        \midrule
        \textbf{Attribute disclosure} & Issuer & \textbf{Subject} & $\leftarrow$ & $\leftarrow$ \\
        \textbf{Characterization} & Issuer & $\leftarrow$ & \textbf{Subject} & $\leftarrow$ \\
        \textbf{Registration} & Registrar & $\leftarrow$ & $\leftarrow$ & \textbf{Subject} \\
        \textbf{Disablement} & Registrar & $\leftarrow$ & $\leftarrow$ & \textbf{Subject} \\
        \bottomrule
    \end{tabular}
    \label{tab:responsibilities}
\end{table}

\subsubsection{IdM Trust Models} \label{sec:definition-paradigm-wallet}

An IdM trust model outlines trust communities for each of its described stakeholder roles. As systems evolved from an isolated model of IdM to defining rules for federation (Section \ref{sec:background-idms-archs}), we observe not only a trend of greater interoperability between an RP and available IdPs, but also a trend of relying less on singular trusted entities. The latter point is reflected in a contemporary focus on ``decentralization''.

While having fewer central entities may benefit the security of personal data in IdM by reducing data concentration at large issuers, this also results in additional \textit{trust burden} on RPs: the number (or complexity) of trust decisions that must be made by a stakeholder when participating in the IdM system. This comes from the verification of credentials from potentially several issuers rather than one IdP. An increase in trust burden is a notable drawback for RPs in IdM, who primarily benefit when sharing burdens with other stakeholders.

\begin{figure}
    \centering
    \includegraphics[width=1\linewidth]{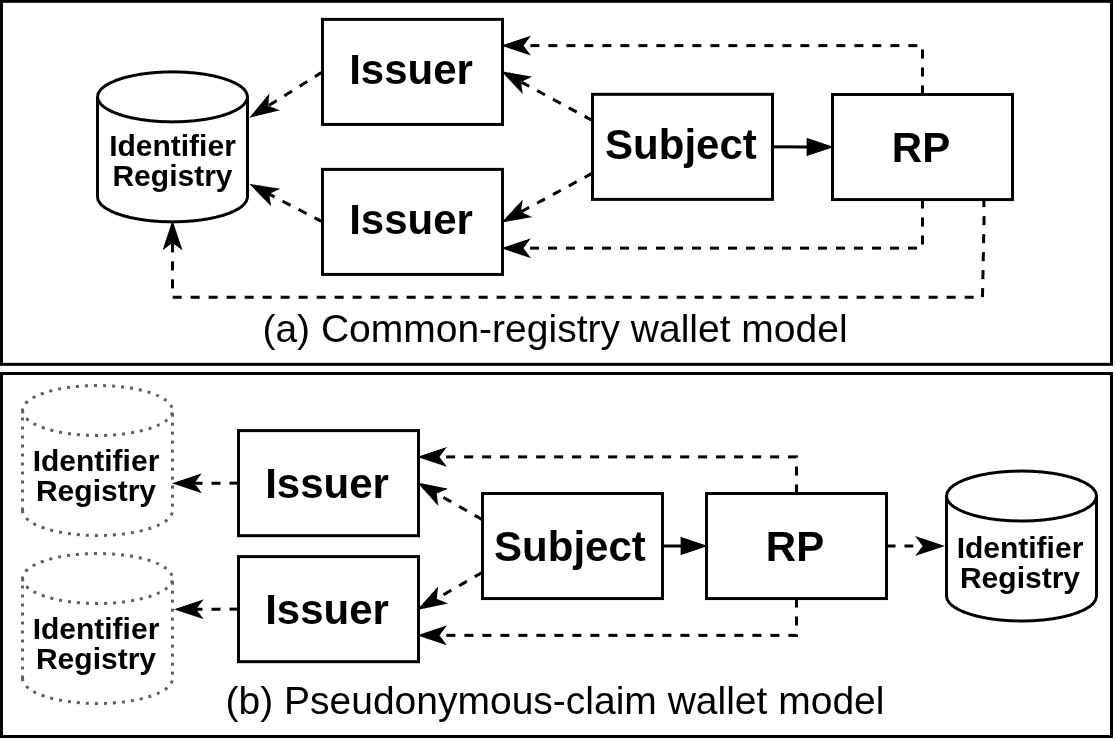}
    \caption{Two wallet-based trust models for stakeholders performing attribute disclosure for a subject identifier. In both, the subject holds credentials from multiple issuers in a digital wallet. Solid arrows indicate flow of data; dashed arrows indicate trust relationships. Dotted entities in (b) are not essential to a model, but included for context.}
    \label{fig:wallet-models}
\end{figure}

To better discuss, we define a category of trust models used in PRIME, IRMA, and SSI: \textit{wallet-based} models. In these systems, the role of IdP is partitioned into issuer and registrar, enabling multiple credential issuers to serve different contexts. A subject collects these credentials in a \textit{digital wallet}: an application that stores issued credentials, and later presents these to RPs. The role of registrar can also be played by one or more entities, which motivates two cases, illustrated by Fig. \ref{fig:wallet-models} and defined next.

\begin{definitionbox}
\label{def:common-registry-wallet}
    The \textit{common-registry wallet} trust model is a wallet-based model of IdM where credential issuers and relying parties agree to use a common identifier registry.
\end{definitionbox}

This trust model reflects the digital wallet approach of many national identity schemes. Here, issuers generate credentials using identifiers expected to be trusted by RPs. To achieve this trust, the role of registrar can be played by a single (highly trusted) entity, or by some consortium of entities operating on a predetermined set of rules.

\begin{definitionbox}
\label{def:pseudonymous-claim-wallet}
    The \textit{pseudonymous-claim wallet} trust model is a wallet-based model of IdM where relying parties use an identifier registry of their choice, but accept to verify credentials from issuers that use pseudonyms from other registries.
\end{definitionbox}

This trust model reflects the digital wallet approach of PRIME and its successors, where attribute claims are disclosed to RPs with identifiers often omitted. Here, the assumption is that an issued credential is always bound to its principal \cite{camenischPrivacyIdentityManagement2005}, such that when the credential is presented to an RP, the RP believes it describes the presenting principal. The principal then establishes an RP-specific pseudonym in the RP's chosen identifier registry.

The SSI system envisioned by its proponents requires a wallet-based model (\ref{prop:indirect-trust})---but precisely which wallet-based model to choose appears, in our view, less important than prescribing the use of a digital wallet.

With the four IdM architectures described in Section \ref{sec:background-idms-archs} (Fig. \ref{fig:idm-lifecycle-models}), we now have six trust models, summarized in Table \ref{tab:trust-models}. We omit two of these from further analysis: the isolated model, as it combines the RP, issuer, and registrar roles, which restricts the choice of control model to provider-administered; and the ad hoc model, which now overlaps unhelpfully with wallet-based models.\footnote{The ad hoc model imposes a similar trust burden on RPs as the wallet-based model, without providing subjects the flexibility to compose attributes from different issuers.}

\begingroup
\def\arraystretch{1.2}
\begin{table}[]
    \centering
    \caption{Six IdM trust models and their trust relationships, in the context of managing a persona. Models not are used in our analysis are denoted by $\dagger$.}
    \begin{tabular}{p{0.22\linewidth}p{0.69\linewidth}}
        \toprule
        \textbf{Trust model} & \textbf{Stakeholder relationships} \\
        \midrule
        $\dagger$\textbf{Isolated} & The RP acts as issuer and registrar, and makes all trust decisions. The subject trusts the RP. \\
        \textbf{Centralized} & One entity acts as issuer and registrar. Both the subject and the RP trust this entity. \\
        \textbf{Federated} & Multiple entities each act as a combined issuer and registrar, subject to a federation agreement. The subject chooses one such entity to trust. The RP trusts all federated entities. \\
        $\dagger$\textbf{Ad hoc} & Multiple entities each act as a combined issuer and registrar. The subject chooses one such entity to trust; the RP decides whether to trust this entity. \\
        \textbf{Common-registry wallet} & One registrar is trusted by issuers and the RP. The subject chooses one or more issuers to trust; the RP decides whether to trust these individually. \\
        \textbf{Pseudonymous-claim wallet} & The RP chooses a registrar it trusts. The subject chooses one or more issuers to trust; the RP decides whether to trust these individually. \\
        \bottomrule
    \end{tabular}
    \label{tab:trust-models}
\end{table}
\endgroup

A digital wallet is viewed by some as key to achieve desired privacy goals around personal information disclosure \cite{babelSelfsovereignIdentityDigital2025}; however, through our framework, we mainly view digital wallets as enabling multi-issuer trust architectures. In fact, we argue that the subject can have significant privacy controls in IdM even in a centralized trust model, if the IdP can be trusted by the subject to act as their agent. SSI proponents appear to imply that subjects more easily trust a digital wallet in this capacity---we do not claim otherwise, but aim to show instead that our framework better accounts for alternative stakeholder requirements.

\subsection{Definition of an SSI System} \label{sec:definition-building}

We now give our definition of a self-sovereign identity system. We express SSI in terms of its chosen trust model (wallet-based) and control model (user-administered), which defines a specific system arrangement. This directly captures \ref{prop:administrate-personas}--\ref{prop:indirect-trust}, but not the (nonfunctional) requirement for public and standardized designs (\ref{prop:open-design}):

\begin{definitionbox}
\label{def:self-sovereign-identity}
    A \textit{self-sovereign identity system} is a wallet-based identity management system in which subjects are given control over registration (and disablement) of the identifiers associated with their personas. Subjects also control the composition of attributes for their personas, and the disclosure of these attributes to relying parties.
\end{definitionbox}

We argue that this definition provides qualities that make it more useful than others in the literature, in that it specifically describes a design choice within IdM, making it more concrete and easier to conceptualize. It also distinguishes SSI from other IdM systems (particularly those commonly debated as SSI, which we might now describe instead as user-disclosed or user-composed models), enabling our analysis of IdM design trade-offs.

\section{Analysis of Proposed SSI Use Cases} \label{sec:justification}

SSI assigns to subjects a significant degree of responsibility over IdM procedures (Table \ref{tab:responsibilities}). This burden is often justified as a way to enable less disclosure of personal information, and to remove the interference of third-parties in managing digital identity (Section \ref{sec:definition-characteristics-classifications}).

However, this is not without cost, and SSI is often fairly criticized for poor usability \cite{satybaldyTaxonomyChallengesSelfSovereign2024, babelSelfsovereignIdentityDigital2025}, increasing accountability of subjects for IdM operations \cite{cheesmanSelfSovereigntyRefugeesContested2022, giannopoulouDigitalIdentityInfrastructures2023, kjorvenSafeInclusiveUnsafe2026}, and requiring significant changes to legacy systems \cite{laatikainenSelfSovereignIdentityEcosystems2021, kudraDigitalIdentityWallets2025,laatikainenSelfsovereignIdentityAdoption2025}. And while SSI places emphasis on the privacy of subjects, this alone does not appear to motivate consumers to switch IdM systems \cite{rossnagelUsersWillingnessPay2014, crosslerRobbingPeterPay2017, schummNoMatterDecentralization}.

In the public sector, achieving SSI's privacy goals is seen to be in pursuit of a public good \cite{weiglSocialConstructionSelfSovereign2022}. The European Union, for instance, has borrowed some SSI concepts in its revision of eIDAS, with a goal to bring \textit{European Digital Identity} (EUDI) wallets to its 450 million citizens by 2027 \cite{schwalmEIDAS20Challenges2022, babelSelfsovereignIdentityDigital2025}. But a primary use case for national \textit{electronic identity} (eID) schemes is to uniquely identify citizens of a state for digital government services (\textit{e-government}) \cite{wihlborgSecureElectronicIdentification2013}. This requires a system property known as \textit{singularity}, which describes an identifier registry that ensures each subject is assigned only one identifier \cite{wangSelfSovereignIdentityGlobalized2020}. As this property requires a registrar to place limits on identifier registration, SSI's requirement for pseudonymity (\ref{prop:independent-registration}) appears to conflict with national eID goals.

Although several authors have explored the benefits of SSI to IdM \cite{yanBlockchaindrivenDecentralizedIdentity2024, babelSelfsovereignIdentityDigital2025}, and identified sources of friction when adopting SSI proposals \cite{bochniaSelfSovereignIdentityOrganizations2024, glocklerSystematicReviewIdentity2024, satybaldyTaxonomyChallengesSelfSovereign2024, kudraDigitalIdentityWallets2025, fathallaSelfSovereignIdentitySecure2026}, the literature lacks a comprehensive explanation of how SSI compares to alternative architectures in its proposed contexts. Indeed, the focus of SSI literature has largely been on how best to implement its desired properties, before evaluating whether SSI is the right choice for IdM \cite{kibarogluSelfSovereignDigital2020, ishmaevSovereigntyPrivacyEthics2021, giannopoulouDigitalIdentityInfrastructures2023, yanBlockchaindrivenDecentralizedIdentity2024, richterSelfsovereignIdentityConceptual2026}. Using our framework, we examine alternative IdM system arrangements and the trade-offs they make relative to SSI. As these may still meet the requirements for a particular context, these trade-offs may be acceptable. For this reason, we also examine proposed use cases for SSI to determine if alternative system arrangements are better suited.

\subsection{Alternatives and Trade-Offs} \label{sec:justification-alternatives}

Here we analyze alternative system arrangements of IdM against the arrangement specific to self-sovereign identity systems: the user-administered control model (Definition \ref{def:user-administered}) and a wallet-based trust model (Definitions \ref{def:common-registry-wallet} and \ref{def:pseudonymous-claim-wallet}). This clarifies how IdM system design decisions present trade-offs for their users in terms of privacy, security, and functionality. Table \ref{tab:appropriate-contexts} summarizes our analysis.

\begingroup
\def\arraystretch{1.4}
\begin{table*}
    \centering
    \caption{Trade-offs of trust and control models, and appropriate uses for each. Models suitable for SSI are italicized.}
    \begin{tabular}{@{}p{0.11\textwidth}@{\hskip2.5pt}p{0.295\textwidth}@{\hskip5pt}p{0.285\textwidth}@{\hskip5pt}p{0.285\textwidth}@{}}
        \toprule
        & \textbf{Benefits} & \textbf{Drawbacks} & \textbf{Appropriate use cases} \\
        \midrule
        \multicolumn{4}{@{}l}{\textbf{Trust model}} \\
        Centralized & Lowest RP trust burden. \newline Supports singularity. \newline Consistent personal data security policies. & Single trust anchor. \newline High personal data concentration. \newline IdP is single point of failure. & When a single registrar for identifiers is practical, and a single credential issuer is appropriate. \\
        Federated & Trust agility for subjects. \newline Personas interoperable across RPs. & Medium personal data concentration. \newline Singularity difficult to coordinate. & When neither a single registrar nor credential issuer is practical, but many candidates exist and can agree to federate. \\
        \textit{Common-registry wallet} & Multiple credential issuers. Supports singularity. Low personal data concentration. & High RP trust burden. & When a single registrar is practical, but attributes are certified by multiple issuers. \\
        \textit{Pseudonymous-claim wallet} & Multiple credential issuers. \newline Low personal data concentration. & High RP trust burden. No identifier interoperability. RPs responsible for singularity. & When a single registrar is not practical, and attributes are certified by multiple issuers. \\
        \midrule
        \multicolumn{4}{@{}l}{\textbf{Control model}} \\
        Provider-administered & Best usability. & Interactive consent to attribute disclosure not guaranteed. Issuer can monitor persona use. Subject does not control persona. & When attribute disclosure is fixed or mandatory, and interactive consent is impractical or not required. \\
        User-disclosed & Interactive consent to attribute disclosure. \newline No issuer surveillance of persona use. & Consent prompts may fatigue subject. \newline Subject does not control persona. & When persona attributes are sensitive to reveal to RPs. \\
        User-composed & Subject associates attribute claims for persona. Issuers cannot aggregate claims in wallet-based trust models. & No recourse for subject in reconstructing personas if credentials are lost or compromised. & When attribute claims from multiple issuers are sensitive to aggregate. \\
        \textit{User-administered} & Subject controls identifiers. \newline Subject is ensured pseudonymity. \newline Prevents registrar from linking pseudonyms. & No recourse for subject if identifier private keys are lost or compromised. \newline Singularity not possible. & When subjects do not trust registrars with disablement of identifiers, or when linkability is crucial to avoid. \\
        \bottomrule
    \end{tabular}
    \label{tab:appropriate-contexts}
\end{table*}
\endgroup

\subsubsection{Usability and Privacy} \label{sec:justification-alternatives-useprivacy}

Several authors have criticized SSI's need for a digital wallet, as it transfers many responsibilities of IdM to subjects \cite{cheesmanSelfSovereigntyRefugeesContested2022, giannopoulouDigitalIdentityInfrastructures2023, kjorvenSafeInclusiveUnsafe2026}. To balance these concerns, a system can be configured in an arrangement of IdM where some control over procedures is transferred back to the registrar or issuer(s), at the risk of compromising user privacy. Assuming a wallet-based trust model, we assess system arrangements that deviate from SSI in their selected control model.

\runin[\footnote{Read as ``moving from user-administered to user-composed model''.}]{User-administered $\rightarrow$\ user-composed} Subjects are no longer in control of registration and disablement procedures, but they might gain recourse in recovering from a lost or compromised identifier. As identifiers in SSI are largely based on public-private key pairs \cite{muhleSurveyEssentialComponents2018, smithDecentralizedKeyManagement2021}, the registrar can support a mechanism for the subject to configure a new key pair for the identifier, or request its disablement \cite{leeSurveyCredentialRevocation2026}. But this new system arrangement may come at the cost of subject privacy, since a user-composed control model re-enables the registrar to require personal (and linkable) information as a condition of registration.

\runin{User-composed $\rightarrow$\ user-disclosed} Here, an authoritative issuer composes all attribute claims for a subject, and potentially manages several of their personas, improving system usability. But this is traded for reduced privacy, as this authoritative issuer can now learn of attribute claims made by other issuers in the system.

\runin{User-disclosed $\rightarrow$\ provider-administered} Responsibility for attribute disclosure reverts to the (authoritative) issuer, and their surveillance of the subject now becomes possible. But this also means the subject no longer needs to ensure the safe disclosure of their personal information to RPs.

\subsubsection{Security} \label{sec:justification-alternatives-security}

By selecting SSI's user-administered control model and varying the trust model instead, we also have a dilemma between competing security goals for personal data: ``decentralization'' and safe storage.

\runin{Wallet-based $\rightarrow$\ federated or centralized} Wallet-based models rely on a trusted personal device to safely store private keys, perform cryptographic operations, and protect its runtime environment from malicious software; but devices maintained by end-users pose risks from outdated software, implementation errors, and user mistakes. If requirements for the federated or centralized trust models are acceptable to subjects, a system designer can choose to offload these risks to a third-party IdP (with a presumably stronger security posture \cite{krulSoKTrustingSelfSovereign2024}) to ensure the integrity and confidentiality of personal data; however, the federated and centralized trust models increase the concentration of stored personal data and introduce single points of failure.

This trade-off illustrates the importance of establishing specific security goals of an IdM system, rather than generalizing one model as more ``secure'' than another.

\subsubsection{Trust Burden and Privacy} \label{sec:justification-alternatives-trustprivacy}

Control models also present trade-offs between trust burden and privacy. Although SSI is positioned to enable minimal disclosure, the RP must have sufficient assurance that attributes disclosed by the subject are valid. This presents operational risks:

\begin{enumerate}
 \item The issuer must perform any credential revocation procedure reliably, which the RP cannot verify.
 \item Dishonest subjects could mislead less-reliable issuers into certifying incorrect claims.
 \item Systems may require RPs to support complex validation logic for attribute claims \cite{bochniaSelfSovereignIdentityOrganizations2024}.
\end{enumerate}

These may be acceptable to RPs if dealing only with low-value transactions; but, if high-value transactions are involved, they may prefer a control model where privacy goals are relaxed in favour of simpler trust requirements.

\runin{User-administered $\rightarrow$\ user-composed} Here, a subject's control over the registration procedure is removed, which enables a registrar to require the subject to provide real-world information. This supports the RP in holding dishonest subjects legally accountable for their actions in the real-world, which alleviates their burden.

\runin{User-composed $\rightarrow$\ user-disclosed} In this configuration, only one issuer is involved in composing a persona, so the RP must only decide to trust one issuer. But this also means the issuer learns all attribute claims for that persona, reducing the subject's privacy.

\runin{User-disclosed $\rightarrow$\ provider-administered} The issuer is now responsible for the regular use of a persona, and the RP delegates its operational risks as a result; however, this issuer may now monitor the subject. In contexts where privacy can be relaxed (or is irrelevant), this trade-off may be valuable.

\subsubsection{Singularity} \label{sec:justification-alternatives-singularity}

The choice of system arrangement either impacts or entirely prevents a system from guaranteeing a unique identifier per subject. As some RPs require their digital services to be delivered in a controlled manner, we now specifically discuss singularity.

\runin{Common-registry wallet $\rightarrow$\ pseudonymous-claim wallet} In a trust model with a single identifier registry, the registrar can detect pseudonyms system-wide; but this becomes challenging to coordinate over multiple registries. A federation agreement could include measures to share registration information with other members to deduplicate identifiers, but in the uncoordinated pseudonymous-claim model, this appears infeasible.

\runin{User-administered $\rightarrow$\ user-composed} The choice of control model also impacts singularity. In the user-administered control model, the registration of a subject cannot be made conditional on deduplication; in contrast, the user-composed model retains this possibility.

\medskip

We conclude that a system arrangement such as SSI cannot suit every IdM context: its usability may exclude nonexpert users; its distribution of personal data places on its users the burden of defending against attackers; its decentralized trust increases operational risks for RPs; and its insistence on a subject's control of identifier registration removes the ability to distinguish primary identifiers from pseudonyms.

\subsection{Evaluation of SSI Use Cases} \label{sec:justification-uses}

We now use our framework to examine prominent use cases for SSI commonly proposed in literature, and determine which IdM system arrangements meet their requirements with the least burden on subjects and RPs. We favour arrangements that optimize for these two stakeholders, as issuers have a stronger incentive to participate in any IdM system---for example, because they are able to monetize personal data \cite{zuboffBigOtherSurveillance2015, smithCorporatisedIdentitiesDigital2020}, or operate with public funding. From this examination, we find that SSI is overly burdensome to adopt for many of its proposed uses.

We identify 15 use cases for SSI in academic literature. We discuss here the 8 cases we find most instructive, and the remainder in Appendix \ref{extra:use-cases}. For each, we evaluate its trust and control requirements, assign one or more system arrangements that we judge to best fit those requirements, and then underline these at the end of each evaluation. Table \ref{tab:use-cases} summarizes all cases, presented roughly in ascending order of fitness for SSI.

\newcommand{\rotatehead}[1]{\rotatebox[origin=l]{90}{\raisebox{-5pt}{#1}}}

\begingroup
\setlength{\tabcolsep}{5pt}
\begin{table}
\centering
\caption{Assignment of system arrangements for use cases of SSI. By Definition \ref{def:self-sovereign-identity}, SSI implies a wallet-based trust model and the user-administered control model (shaded columns); cases that fit this definition are below the dividing line. Use cases prefixed with a dot are evaluated in Section \ref{sec:justification-uses}; others in Appendix \ref{extra:use-cases}.}
\begin{tabular}{@{}c@{\hskip2pt}p{0.35\linewidth}cc>{\columncolor[gray]{0.82}}cc>{\columncolor[gray]{0.82}}cccc}
    \toprule
    && \multicolumn{3}{c}{\textbf{Trust model}} && \multicolumn{4}{c}{\textbf{Control model}} \\
    \cmidrule[\lightrulewidth]{3-5}\cmidrule[\lightrulewidth]{7-10}
    \rowcolor{white}
    \multicolumn{2}{@{}l}{\textbf{$\big\downarrow$ Use case}} & \rotatehead{Centralized} & \rotatehead{Federated} & \rotatehead{Wallet-based} && \rotatehead{User-admin.} & \rotatehead{User-composed} & \rotatehead{User-disclosed} & \rotatehead{Provider-admin.} \\
    \midrule
    & Business permits & \fullcircle & \nocircle & \nocircle && \nocircle & \nocircle & \fullcircle & \fullcircle \\
    \textbullet & Electronic KYC & \fullcircle & \fullcircle & \nocircle && \nocircle & \nocircle & \fullcircle & \fullcircle \\
    \textbullet & Mobile roaming & \nocircle & \fullcircle & \nocircle && \nocircle & \nocircle & \nocircle & \fullcircle \\
    & Event ticketing & \fullcircle & \nocircle & \nocircle && \nocircle & \nocircle & \fullcircle & \nocircle \\
    & Transportation & \nocircle & \fullcircle & \nocircle && \nocircle & \nocircle & \fullcircle & \nocircle \\
    & Electronic voting & \fullcircle & \nocircle & \nocircle && \fullcircle & \nocircle & \fullcircle & \nocircle \\
    & Undocumented persons & \fullcircle & \fullcircle & \nocircle && \nocircle & \nocircle & \fullcircle & \nocircle \\
    \textbullet & Electronic health records & \fullcircle & \nocircle & \fullcircle && \nocircle & \nocircle & \fullcircle & \nocircle \\
    \textbullet & Age assurance & \nocircle & \nocircle & \fullcircle && \nocircle & \nocircle & \fullcircle & \nocircle \\
    & Electronic prescriptions & \nocircle & \nocircle & \fullcircle && \nocircle & \fullcircle & \fullcircle & \nocircle \\
    \textbullet & Education credentials & \nocircle & \nocircle & \fullcircle && \nocircle & \fullcircle & \fullcircle & \nocircle \\
    & Human resources & \nocircle & \nocircle & \fullcircle && \nocircle & \fullcircle & \nocircle & \nocircle \\
    \hline
    & Metaverse & \nocircle & \fullcircle & \fullcircle && \fullcircle & \fullcircle & \nocircle & \nocircle \\
    \textbullet & Healthcare IoT (IoHT) & \nocircle & \nocircle & \fullcircle && \fullcircle & \fullcircle & \nocircle & \nocircle \\
    \textbullet & Supply chain certification & \nocircle & \nocircle & \fullcircle && \fullcircle & \nocircle & \nocircle & \nocircle \\
    \bottomrule
\end{tabular}
\label{tab:use-cases}
\end{table}
\endgroup

\subsubsection{Electronic know-your-customer (eKYC)} \label{sec:justification-uses-ekyc}

To reduce the occurrence of financial fraud and money laundering, financial institutions are often required to perform KYC processes to establish a legal identity for new clients \cite{hannanSystematicLiteratureReview2023}; eKYC involves the use of mechanisms that can be performed electronically. Specialized eKYC providers are commonly relied upon, enabling reuse of the setup and results of these processes across financial institutions \cite{schlattDesigningFrameworkDigital2022, hannanSystematicLiteratureReview2023}. Proponents of SSI argue that the concentration of personal data at eKYC providers motivates the use of digital wallets instead, allowing clients both to control the information shared with these providers, and to store (and later present) a provider's KYC results \cite{soltaniNewApproachClient2018, schlattDesigningFrameworkDigital2022}.

\textbf{Trust evaluation}: The state is a natural registrar for eKYC processes. With eID, a financial institution may itself be able to authenticate its clients at low cost, eliminating third-party service providers. If eID is unavailable or remains costly to authenticate, verification would continue to rely on an ecosystem of one or more trusted KYC providers---but any subject would presumably collect claims from only one such provider, making a wallet-based model unsuitable (\underline{Centralized} or \underline{Federated}).

\textbf{Control evaluation}: KYC regulations are likely to specify which subject attributes are to be verified. At minimum, this implies a subject with no control over characterization and registration. Having a subject's consent before sharing attributes with a financial institution may still be desirable, although refusal would likely prevent the institution from establishing the client relationship (\underline{Provider-administered} or \underline{User-disclosed}).

\subsubsection{Mobile roaming} \label{sec:justification-uses-roaming}

When a mobile subscriber leaves the coverage area of their home mobile network operator (MNO), roaming service relies on the visited MNO authenticating the subscriber, subject to a roaming agreement between the two MNOs \cite{kellerRoaming5GSystem2021}. In 5G systems, the home MNO performs this authentication process, but this can incur significant delays \cite{xuIdentityManagementAuthentication2020, kellerRoaming5GSystem2021}. SSI is proposed so that the underlying subscriber performs authentication instead, improving the efficiency of this setup \cite{xuIdentityManagementAuthentication2020, garzonDecentralizedIdentifiersSelfSovereign2022}.

\textbf{Trust evaluation}: The proposed use of digital wallets for setup efficiency does not change the need for roaming agreements, which are negotiated between MNOs in a federated fashion. Since most subjects only require one mobile subscription (from one issuer) at a time, a wallet-based model offers no benefit to most subjects (\underline{Federated}).

\textbf{Control evaluation}: The authentication process involves networking layers not typically exposed to the subscriber. Seamless roaming is also expected \cite{shenoyFrameworkSeamlessRoaming2005}, which likely conflicts with an interactive attribute disclosure procedure. Giving control over identifiers to the mobile subscriber could aid with service portability to another network operator \cite{xuIdentityManagementAuthentication2020}, but this would require an industry-wide identifier registry recognized by all MNOs, which appears unlikely (\underline{Provider-administered}).

\subsubsection{Electronic voting} \label{sec:justification-uses-voting}

Electronic voting challenges include ballot privacy and integrity, voter coercion, and system transparency \cite{meterDesignDistributedVoting2015, huangApplicationBlockchainTechnology2021}. Blockchain technology has been positioned to enable voting systems with immutable ballots and transparent records \cite{huangApplicationBlockchainTechnology2021}, and SSI as the IdM layer for such systems. In BP-Vot \cite{baniataBPVotBlockchainBasedEVoting2025}, an election authority authenticates the voter's legal identifier, then privately associates this identifier to the voter's desired key pair for signing an issued ballot. Other schemes that provide anonymously signed ballots are achieved without involving the election authority in registering signing key pairs \cite{hainesSoKSecureEVoting2023}, and these may also involve SSI.

\textbf{Trust evaluation}: To manage registration rules and restrict the number of ballots per subject, the election authority must act as registrar and sole issuer (\underline{Centralized}).

\textbf{Control evaluation}: In BP-Vot, a signing key is created by the subject but made eligible to vote by the election authority; however, anonymously signed ballots justify a fully subject-administered persona. The exact approach used to preserve ballot privacy would determine the appropriate control model (\underline{User-disclosed} or \underline{User-administered}).

\subsubsection{Electronic health records (EHR)} \label{sec:justification-uses-ehr}

Fragmentation of health records across information systems makes a complete medical history difficult to acquire \cite{yaqoobBlockchainHealthcareData2022}. This is driven partly by a lack of interoperability between these systems, as EHRs are often formatted differently, making record transfers costly \cite{houtanSurveyBlockchainBasedSelfSovereign2020, yaqoobBlockchainHealthcareData2022}. Also, healthcare organizations have suffered many data breaches \cite{yaqoobBlockchainHealthcareData2022, kwonUnravelingImpactData2025}, motivated by a high concentration of personal data \cite{seidiSecuringEnsuringConfidentiality2025}. SSI is proposed to enable a patient to store EHRs themselves in a standardized data format, and to selectively share these with healthcare providers \cite{baiSelfSovereigntyIdentityManagement2022}.

\textbf{Trust evaluation}: The delivery of healthcare is normally regulated and tied to a legal identifier. This implies the state as registrar and only trust anchor for organizations. A central repository for EHRs would ensure a single set of security policies for records; however, an approach based on digital wallets may be reasonable, owing to a history of breaches (\underline{Centralized} or \underline{Common-registry wallet}).

\textbf{Control evaluation}: Control over attribute disclosure is well-motivated due to sensitive medical information. But considering the desire for complete medical histories, finer control over which EHRs to associate with personas seems unjustified (\underline{User-disclosed}).

\subsubsection{Age assurance} \label{sec:justification-uses-assurance}

Several jurisdictions have restricted certain digital services to subjects over a particular age, requiring RPs to verify or estimate age to some level of confidence \cite{zafeiropoulouAgeVerificationContext2025, shaffiqueBehaviouralProfilingAge2026}. Many methods involve either a subject presenting their photo identification card or biometrics, or building a profile of their behaviour or activities \cite{adibImprovisingAgeVerification2023, shaffiqueBehaviouralProfilingAge2026}; these create significant privacy and security risks \cite{zafeiropoulouAgeVerificationContext2025}. SSI has been proposed for the subject to disclose certified age attributes, enabling their access to a service on that basis alone \cite{zafeiropoulouAgeVerificationContext2025}.

\textbf{Trust evaluation}: The state can serve as a trust anchor for this use case; however, as some age-restricted services are sensitive (e.g., explicit websites), disclosing a legal identifier with the service provider may not be suitable. This motivates use of unlinkable, private credentials that allow the subject to remain pseudonymous (\underline{Pseudonymous-claim wallet}).

\textbf{Control evaluation}: Subject responsibility for attribute disclosure is reasonable here, but as the persona would only involve one attribute claim (certified by one issuer), characterization would unreasonably harm usability. Since the identifier is not disclosed, control over its lifecycle is not relevant (\underline{User-disclosed}).

\subsubsection{Education credentials} \label{sec:justification-uses-education}

Institutions that offer education programs to students typically issue credentials attesting to their completion, but these are digitized inconsistently \cite{chanBlockchainAssistedSelfSovereignIdentities2025}. A student may also complete several programs from various institutions, which results in a fragmented educational history \cite{grechBlockchainSelfSovereignIdentity2021, chanBlockchainAssistedSelfSovereignIdentities2025}. SSI is proposed to enable the collection of standardized, verifiable education credentials in a digital wallet \cite{grechBlockchainSelfSovereignIdentity2021, chanBlockchainAssistedSelfSovereignIdentities2025}.

\textbf{Trust evaluation}: State-accredited institutions would likely rely on a legal identifier; however, credentials from nonaccredited or international institutions may use alternative identifiers. With many possible issuers, and no clear trust anchor, a common registry or federation may be entirely impractical \cite{kudraDigitalIdentityWallets2025} (\underline{Pseudonymous-claim wallet}).

\textbf{Control evaluation}: Educational history may be considered private information, and therefore undesirable for a single issuer to learn completely, motivating a student's control over characterization. But student control over identifiers is unreasonable, as institutions might rely on legal identifiers (\underline{User-disclosed} or \underline{User-composed}).

\subsubsection{Internet of healthcare things (IoHT)} \label{sec:justification-uses-ioht}

Health monitoring devices aim to provide continuous, portable, and reliable tracking of a patient \cite{vermaComprehensiveReviewInternet2023}. The resulting IoHT data is multimodal, originating from smartphones and various wearable devices \cite{islamMultilevelFeatureFusion2023, vermaComprehensiveReviewInternet2023}. Relying on several devices, potentially from different manufacturers, creates a fragmented picture of the patient's health across IdM systems \cite{yaqoobBlockchainHealthcareData2022}; yet, the aggregation of this data presents a significant risk to patient privacy \cite{coccoSelfSovereignIdentityBlockchain2024}. SSI has been proposed to perform this aggregation, with the patient storing all certified sensor data \cite{liangDecentralizedAccountabilitySelfsovereignty2018}.

\textbf{Trust evaluation}: Patients may use multiple devices from different providers, motivating a wallet-based model. IoHT does not imply the use of a legal identifier, so the many issuers and RPs need not agree on identifier registries (\underline{Pseudonymous-claim wallet}).

\textbf{Control evaluation}: As the patient must privately aggregate data from various sources, they require control over characterization. It is unclear whether this extends to identifiers; one argument is that a device provider can shut down, resulting in identifiers that can no longer be authenticated. For this reason, we allow for patient-controlled identifiers (\underline{User-composed} or \underline{User-administered}).

\subsubsection{Supply chain certification} \label{sec:justification-uses-supply}

Disclosing information about a product's supply chain to consumers may be required by regulation or commercially advantageous \cite{coccoBlockchainSelfSovereign2021, heessEnhancingTrustGlobal2024}. But manufacturers are also motivated to keep their suppliers confidential from competitors \cite{menonBlockchainTechnologyTransparency2024, heessEnhancingTrustGlobal2024, alarEvaluatingSelfsovereignIdentity2026}. Several certification marks exist that attest to an audited supply chain, and manufacturers may pursue multiple of these, from several certifying bodies \cite{coccoBlockchainSelfSovereign2021}; however, a central authority for supply chain information is lacking \cite{heessEnhancingTrustGlobal2024}, and its verification is slow and costly \cite{coccoBlockchainSelfSovereign2021}. SSI has been suggested to establish verifiable supply chains \cite{coccoBlockchainSelfSovereign2021, fritzHealthcareSupplyChain2021, alarEvaluatingSelfsovereignIdentity2026} and minimize confidential data shared \cite{heessEnhancingTrustGlobal2024, shehuDecentralisedSupplyChain2025, alarEvaluatingSelfsovereignIdentity2026}.

\textbf{Trust evaluation}: As several certification marks can apply for a product, a wallet-based model is justified here. No single registry will have the trust of all stakeholders, so each certification process drives the choice of identifier registry (\underline{Pseudonymous-claim wallet}).

\textbf{Control evaluation}: Since no single authority exists for confidential supply chain information, a manufacturer will likely want control over the accumulation of claims. A manufacturer in control of its identifiers also guards against a registrar that might choose to unfairly restrict participation in the system (\underline{User-administered}).

\medskip

From our assignment of system arrangements (Table \ref{tab:use-cases}), SSI only appears to suit 3 of the 15 use cases we evaluated. Of these three, two aim to protect confidential data (Sections \ref{sec:justification-uses-ioht} and \ref{sec:justification-uses-supply}), but the other involves a metaverse with limited real-world value (Appendix \ref{extra:metaverse}).

\section{Summary Critique} \label{sec:discussion}

Having completed our evaluation of SSI use cases, we now consider and discuss the most significant issues that affect the suitability of SSI as a reasonable choice for an IdM system. In general, these indicate that it is difficult to find use cases for which SSI is justified.

\subsection{Designation of Trust Anchors} \label{sec:discussion-role-anchoring}

Many proposed use cases have justified a wallet-based model by arguing it avoids reliance on a small number of entities. This is often expressed as a benefit for data security: (1) by reducing the concentration of personal data, particularly at large IdPs; and (2) by reducing single points of failure that leave systems vulnerable to targeted attacks. While this seems reasonable, the wallet-based models implied by SSI also shift the burden of determining appropriate trust anchors to individual RPs.

We argue that when the security of personal data can be supported in other ways (such as the use of distributed data stores to ensure availability \cite{domaschkaReliabilityAvailabilityProperties2014}), RPs benefit from non-SSI trust models with fewer trust anchors. Notably, the federated model reduces trust burden while maintaining some of the distributivity of wallet-based models.

\subsection{Suitability for Regulated Use Cases} \label{sec:discussion-role-legal}

A significant number of proposed use cases involve regulated contexts (e.g., banking, healthcare, education). Contemporary eID schemes support the use of credentials that are reliable for RPs while maintaining subject privacy \cite{pohnEIDSelfSovereignIdentity2021, sitouahSelfSovereignIdentityEIDAS2026}, and these appear to best implement many of the SSI use cases we assign a centralized trust model in Table \ref{tab:use-cases}. We argue it is unreasonable to choose SSI when suitable eID schemes impose less burden on users.

Conversely, we find that digital wallets can fit some multinational use cases. For example, education credentials may be issued to a subject identified with distinct national identifiers, and a digital wallet can help to aggregate these credentials (Section \ref{sec:justification-uses-education}). However, the use of any legal identifier would still fundamentally conflict with SSI's requirement for user-administered identifiers.

\subsection{Need for Interactive Consent} \label{sec:discussion-role-consent}

A point of contention for user-disclosed IdM systems is an increase in consent prompts, which may fatigue the subject and lead to over-disclosure of personal information \cite{dhamijaSevenFlawsIdentity2008}. Our discussion of mobile roaming suggests that consent should not always aim to be interactive. Furthermore, cases such as eKYC require a specific disclosure of personal information before an RP can transact with a subject. In these cases, SSI would unreasonably trade control over attribute disclosure for poorer usability.

Where digital wallets may still be applicable, a user interface allowing the subject to preset consent preferences would reduce the number of interactive prompts. But we observe that here, the digital wallet is simply enforcing the subject's consent preferences as their agent---a role that an IdP can perform in a centralized or federated model with better usability.

\subsection{Control Over Identifier Lifecycle} \label{sec:discussion-role-control}

In Section \ref{sec:definition-paradigm-uci}, we find that the main property distinguishing SSI from other IdM systems is a subject's management of their identifiers with the user-administered control model. While this enables new privacy controls, these controls appear difficult to justify for two reasons:

\begin{enumerate}
    \item Some SSI proponents warn of the risk of a registrar censoring subjects from participating in an IdM system. However, in practice, censorship-resistance as a property does not appear to motivate consumers to switch from other IdM systems \cite{crosslerRobbingPeterPay2017}.
    \item Others imply that registrars should never be able to link pseudonyms. But this risk may be overstated: a registrar aiming to monitor a subject requires colluding with each RP to whom the subject specifically presents its credentials, and a registrar aiming to aggregate attribute claims requires colluding with the issuers of those credentials.
\end{enumerate}

In our view, it is not clear that the claimed benefits of SSI's user-administered control model compensate for the reduced usability of subject-managed identifiers, motivating careful consideration of the need for this model.

\subsection{Subject Expectations for Privacy} \label{sec:discussion-role-privacy}

SSI aims to minimize the trust required by subjects in other stakeholders, achieving greater privacy while preserving the reliability of authentication and attribute disclosure. But subjects may not view all other stakeholders as untrustworthy.

Control models can be viewed in terms of whom the subject gains additional privacy from: in the user-disclosed model, the subject controls information disclosed to RPs; in user-composed, the subject also prevents issuers from aggregating their claims; in user-administered, the subject also avoids a registrar collecting personal information.

Our evaluation of use cases (Table \ref{tab:appropriate-contexts}) finds a near-universal fit for control models (all except provider-administered) that specify a subject's control over attribute disclosure. This is reflected in how subjects tend to distrust RPs. However, issuers and registrars are more reasonably trusted, as seen in widely deployed IdM models that rely on IdPs (Fig. \ref{fig:idm-lifecycle-models}). Unless particularly sensitive data is involved, IdM system designers can avoid the usability disadvantages of SSI's user-administered control model by selecting a model with more modest privacy controls.

\subsection{Using SSI for Interoperability} \label{sec:discussion-role-interoperability}

Several use cases for SSI involve a desire to reduce interoperability issues. While it is appealing for systems to use open, common standards (\ref{prop:open-design}), adopting data models and protocols that realize SSI systems should be separate from adopting SSI's functional properties (\ref{prop:administrate-personas}--\ref{prop:indirect-trust}), which impose burdens on system users.

Separately, while these standards may enable syntactic interoperability, neither they nor SSI itself provide a common interpretation for attributes stored within credentials. EHRs exemplify this issue, as certified data about a patient's health may be described with semantics specific to the issuing medical facility. Resolving these interoperability challenges will likely require context-specific initiatives \cite{pokharelModularThreeLayered2026}, and not an agreement to use SSI.

\subsection{Multi-Purpose Digital Wallets} \label{sec:discussion-role-multipurpose}

SSI appears to be a good fit when an IdM system aims to serve multiple use cases. This stems from SSI's flexibility: a wallet-based trust model supports multiple issuers, and a user-administered control model enables a wide range of privacy controls. For example, a centralized and user-disclosed system suits the EHR use case well, but with a wallet-based, user-administered SSI system, the IoHT use case can also be implemented (Table \ref{tab:use-cases}).

This flexibility often leads to ``mission creep'' by SSI proponents \cite{ishmaevSovereigntyPrivacyEthics2021}. Although consumers may prefer an IdM system that can be reused for several purposes \cite{rossnagelUsersWillingnessPay2014}, this may result in tying use cases with modest privacy requirements to a system that imposes unnecessary burdens on subjects and RPs. Therefore, it may still be preferred to pursue separate IdM systems for distinct uses.

\medskip

In summary, we find that the idealism of SSI runs into several practical challenges relating to trust management, the suitability of privacy controls, and the existence of alternative IdM models that more simply address the requirements of a particular use case. These issues help explain the poor fit of SSI in most IdM contexts.

\section{Related Work}

To the best of our knowledge, our work is the first to systematically evaluate SSI on a wide spectrum of use cases against alternative IdM systems, and the first to unify trust and control properties of IdM systems under one comparative framework.

Ansaroudi, Carbone, Sciarretta, and Ranise \cite{ansaroudiControlNothingTrust2023} surveyed digital wallet applications for their trust anchors and credential sharing methods, but considered the two aspects separately, and did not examine how subject controls in IdM can extend beyond attribute disclosure.

Several authors have examined the suitability of SSI systems to IdM, but do not compare this to the suitability of other available systems. Yan, Zhao, Liu, and Luo \cite{yanBlockchaindrivenDecentralizedIdentity2024} derived four characteristics of IdM, and evaluated whether proposed decentralized IdM systems can achieve these. Although they concluded that such systems are well-suited as IdM systems, they did not investigate whether they were better suited than other approaches. Similarly, Babel et al. \cite{babelSelfsovereignIdentityDigital2025} assigned benefits of SSI to IdM stakeholders in their literature review, and claimed efficiencies in credential issuance and verification, but did not discuss trade-offs.

Others identified sources of friction when adopting SSI proposals, but did not assess whether this justified alternatives to SSI. Bochnia, Richter, and Anke \cite{bochniaSelfSovereignIdentityOrganizations2024} listed requirements for organizations to serve as digital wallet holders, and identified gaps in existing SSI proposals, but did not compare with existing systems for these requirements. Glöckler, Sedlmeir, Frank, and Fridgen \cite{glocklerSystematicReviewIdentity2024} surveyed 12 experts to develop IdM requirements and judge their SSI system prototype, but focused questions on improving the prototype rather than comparing it to other models. Kudra et al. \cite{kudraDigitalIdentityWallets2025} referred to their prior experiences implementing digital wallet projects to describe challenges, but expressed issues mainly around the maturity of SSI, and did not evaluate their experience against traditional IdM solutions. Work by Satybaldy, Ferdous, and Nowostawski \cite{satybaldyTaxonomyChallengesSelfSovereign2024} and Fathalla, Azab, Xin, and Wu \cite{fathallaSelfSovereignIdentitySecure2026} contribute taxonomies on challenges for SSI systems, but neither compared to existing IdM systems.

In the work most similar to ours, Rieger, Roth, Sedlmeir, Fridgen, and Young \cite{riegerOrganizationalIdentityManagement2024} discussed several trade-offs when selecting an IdM system, and argued that some IdM architectures handle these better than others. They viewed the wallet-based model to best balance control and responsibility, and the federated model to best balance convenience and security; however, they did not consider usability, trust burden, privacy, or the specific use cases envisioned for the IdM system.

\section{Concluding Remarks}

Despite significant progress in the standards, design patterns, and technologies to implement SSI, our evaluation finds that SSI systems are a poor fit for almost all IdM use cases considered. SSI prioritizes a subject's privacy controls and a distrust in central authorities, but at the cost of poorer usability, complex trust decisions, and an inability to limit pseudonymity. While these trade-offs appear to fit a few use cases involving sensitive data (Table \ref{tab:use-cases}), the adoption of SSI should be measured against alternative approaches to IdM for any particular context.

Smethurst \cite{smethurstDigitalIdentityWallets2023} argues that SSI is rooted in the idealism of blockchain applications, which share a similar lack of comparison with existing solutions \cite{naqviEvidenceBasedBlockchainFindings2020}. Frustrations over how major IdPs handle the privacy and security of personal data certainly motivate some idealism, but without suitable use cases or viable business models, we should expect issuers and RPs to be slow to build and maintain infrastructure for SSI \cite{sunBillionKeysFew2010}---a natural outcome for an idea focused mainly on the needs of subjects, and expert technical subjects at that.

For SSI to succeed in IdM, we suggest that future work focuses on justifying its adoption by (and appeal to) all stakeholders, not just subjects, and examines in detail the burdens imposed on each role. We encourage further research that explores how to reduce the usability burdens of digital wallets \cite{satybaldyTaxonomyChallengesSelfSovereign2024, babelSelfsovereignIdentityDigital2025}, as SSI will inevitably involve nonexpert users, mirroring similar challenges in the adoption of FIDO2 authentication on the web \cite{ghorbanilyastaniFIDO2KingslayerUser2020}. To address the trust complexity imposed on RPs, we also see a need for work exploring how trust can be better managed in multi-issuer models (cf. \cite{turcoSurveyChartingTrust2027}). Finally, as schemes such as the EUDI wallet near deployment, we believe more analysis is needed on potential conflicts between privacy preservation for subjects in IdM and legal identification requirements (particularly singularity).

\bibliography{IEEEabrv,paper}

\appendices

\section{Discussion of Characteristics} \label{extra:heuristics}

Here we provide additional discussion of characteristics C1--C22, synthesized in Section \ref{sec:definition-characteristics-heuristics} and summarized in Table \ref{tab:heuristics}, to identify how these overlap in their intentions. We also comment on the suitability and redundancy of some specific characteristics. This informs our required properties \ref{prop:administrate-personas}--\ref{prop:open-design}, described in Section \ref{sec:definition-characteristics-classifications}.

First, many characteristics refer to a desired degree of control over persona attributes and their disclosure. Control (C5) is the clearest example, but Single Source (C6) and Consent (C10) also imply the holder's explicit participation. Protection (C4) upholds assumed data protection rights, such as a right-to-be-forgotten. It can also be reasoned that Usability (C9) and Recoverability (C12) support the management of personas by error-prone users. If we instead evaluate which system actions are forbidden from occurring against the holder's wishes, we can see that Persistence (C3), Access (C11), Autonomy (C13), and Portability (C14) also overlap.

We also group characteristics that enable the subject to define themselves within the system. Existence (C1) provides for personas that can describe a subject in ways meaningful to them. This could mean personas that express a subject's distinct roles \cite{holzmerTaxonomyModernUsercentric2025}; to us, this implies that the subject must be allowed to maintain multiple personas, which may motivate Cost (C22). Autonomy (C13) also implies that the creation of a new persona must not require reliance on a central authority, which might refuse the registration of an associated identifier. Finally, we can associate Representation (C2) to this group, since the available attribute names for a persona should not be prescribed by the system.

Another theme is the use of public, standardized algorithms and data models to build the system. This is the main point of Standard (C16), and relates to support for Interoperability (C17), Compatibility (C18), and Transparency (C19). Public algorithms enable Heterarchical (C15), since any entity can run the required software to participate in any role. The use of common data models for personas and associated attribute claims can also support Portability (C14) \cite{tothSelfSovereignDigitalIdentity2019}. Finally, a system relying on license-free algorithms reduces its Cost (C22).

Other characteristics do not necessarily fit into overlapping themes, but nevertheless express what appear to be core requirements. Minimization (C7) reflects an important motivation for SSI in literature, which is the ability to reduce the amount of personal information shared with others. Another is the use of a reliable trust architecture that enables digital wallets, best captured by Reliability (C20), and enabling Verifiability (C8).

We note that not all characteristics described are universally suitable for IdM systems, influencing their inclusion in our proposed SSI definition. Single Source (C6), for example, would disallow attribute claims that the holder has not approved. Representation (C2) could reasonably be omitted in human-centred SSI systems (e.g., in education or healthcare). Compatibility (C18) expresses interoperability with existing IdM systems, but we do not view this as a universal requirement.

Finally, we omit redundant characteristics that are reasonably viewed as requirements for any generic IdM system: Protection (C4), Verifiability (C8), Usability (C9), Recoverability (C12), Security (C21), and Cost (C22).

\section{Additional Evaluation of SSI Use Cases} \label{extra:use-cases}

Here we provide the evaluation details for the 7 nondotted use cases summarized in Table \ref{tab:use-cases} of Section \ref{sec:justification-uses}.

\subsection{Business permits}

Businesses are sometimes required by a state to obtain a permit, enabling them to operate in regulated sectors. These credentials may need to be disclosed to (and verified by) other businesses to satisfy regulations. Paper credentials require manual verification of their authenticity, leading to inefficiencies \cite{guggenbergerDesigningCrossorganizationalIdentity2023}. SSI has been proposed to standardize the transfer and authentication of these credentials: Guggenberger, Kühne, Schlatt, and Urbach \cite{guggenbergerDesigningCrossorganizationalIdentity2023} illustrate with digital marketplace operators in Germany, whom the state requires to verify and record tax registration details from suppliers of the goods they sell.

\textbf{Trust evaluation}: Although \cite{guggenbergerDesigningCrossorganizationalIdentity2023} rules out the use of a centralized authority, the authors point to ``political and legal barriers'' in justifying this. We argue that since these businesses are both regulated and issued credentials by the state, it is the most appropriate registrar for this use case. A need for other issuers, which would motivate a wallet-based model, was not identified (\underline{Centralized}).

\textbf{Control evaluation}: Our determination is influenced by the state's desired involvement in the disclosure of business permits: it is certainly desirable for a business to keep its relationships private, but a state may wish to monitor these relationships. In this single-issuer and single-identifier use case, the need for control over personas and the identifier lifecycle is unjustified (\underline{Provider-administered} or \underline{User-disclosed}).

\subsection{Event ticketing}

Event ticketing systems aim for convenient event ticket purchases, but suffer from significant bot activity and ticket scalping \cite{feulnerExploringUseSelfsovereign2022, harmandaSystematicLiteratureReview2024}. The use of identity verification is a common approach to address this issue, but this can be inconvenient for the ticket holder, and may divulge more personal information than required \cite{feulnerExploringUseSelfsovereign2022}. SSI is proposed to enable efficient identity verification similar to eKYC (Section \ref{sec:justification-uses-ekyc}), but here the legal identifier is used to achieve singularity for limiting tickets to one per subject.

\textbf{Trust evaluation}: The use of a legal identifier implies the state as a natural registar. If eID is provided by the state, leveraging this would make a good fit for event ticketing systems. Otherwise, while third-party identity verification seems at first to motivate a federated trust model, singularity requirements would still suggest each RP to restrict the choice to a single issuer (\underline{Centralized}).

\textbf{Control evaluation}: Some systems may involve additional personal information from the subject, particularly if tickets are age-restricted or mailed to a home address; we would argue for a subject's control over their disclosure to RPs, but this sensitive information would still need to be collected by the (sole) issuer for issuing tickets. Since scalping prevention precludes pseudonyms, the subject should not control identifiers (\underline{User-disclosed}).

\subsection{Transportation}

A few proposals leverage SSI for transportation systems that involve potentially multiple operators for a single trip. Typically, each operator has its own model for payment, creating a fragmented ecosystem with distinct user accounts for each \cite{bothosLeveragingBlockchainOpen2019, stockburgerBlockchainenabledDecentralizedIdentity2021}. Stockburger, Kokosioulis, Mukkamala, Mukkamala, and Avital \cite{stockburgerBlockchainenabledDecentralizedIdentity2021} refer to an EU ``smart ticketing'' initiative that enables a single ticket granting the subject access to multiple transit services. They argue that SSI can avoid correlation of activity, while still allowing for discount pricing as a student or senior. Richter and Anke \cite{richterExploringPotentialImpacts2021} propose instead to apply SSI to electric vehicle charging, removing the need for intermediaries between a charging point operator and the payment provider by authorizing the session through the subject's digital wallet.

\textbf{Trust evaluation}: Fundamentally, this use case involves operators (RPs) coordinating remuneration for services provided to the subject through a single payment provider (issuer). These rely on federation agreements to achieve interoperability \cite{bothosLeveragingBlockchainOpen2019}. The desire for interoperable tickets indicates that this use case does not envision a subject relying on multiple issuers, which appears to rule out the need for a wallet-based trust model (\underline{Federated}).

\textbf{Control evaluation}: In \cite{stockburgerBlockchainenabledDecentralizedIdentity2021}, the payment provider verifies personal information about the subject to discount fares. The decision to then share this information with operators should only happen with the subject's consent; however, this implies that the subject is comfortable with the payment provider characterizing their persona, meaning a user-composed control model is unnecessary (\underline{User-disclosed}).

\subsection{Undocumented persons}

Several international organizations have expressed interest in SSI to provide a portable persona for individuals that either were not issued a legal identity, or were forced to emigrate \cite{derSelfsovereignIdentityOpportunities2017, beduschiDigitalIdentityContemporary2019, wangSelfSovereignIdentityGlobalized2020, pohnEIDSelfSovereignIdentity2021, cheesmanSelfSovereigntyRefugeesContested2022}. Undocumented individuals would then be able to access some basic services which require identification \cite{wangSelfSovereignIdentityGlobalized2020}. The use of digital wallets is also promoted to reduce surveillance of subjects, particularly relevant in political asylum \cite{wangSelfSovereignIdentityGlobalized2020, cheesmanSelfSovereigntyRefugeesContested2022}.

\textbf{Trust evaluation}: A legal-like persona implies an IdM system that supports singularity. Although this can be achieved by a system operated by the refuging state, a desire for portability suggests a federation. A wallet-based model might be useful for collecting credentials unrelated to legal-like identification, but this is considered in Section \ref{sec:discussion-role-multipurpose} instead (\underline{Centralized} or \underline{Federated}).

\textbf{Control evaluation}: Personas would likely contain significant personal information, warranting control over attribute disclosure. This also helps avoid surveillance by credential issuers. In contrast, control over characterization does not appear justified, as it appears reasonable to have one issuer authenticating subject attributes. Singularity also precludes control over the identifier lifecycle (\underline{User-disclosed}).

\subsection{Electronic prescriptions}

Processing paper prescriptions is generally inefficient and error-prone, and may not account for falsification or double-counting of the prescription \cite{schlattHarmonizingSensitiveData2023, barrosSovereignRxElectronicPrescription2024}. Current solutions to digitize prescriptions involve centralized intermediaries, which store a high concentration of personal health data; SSI is suggested to have the patient store these as credentials in their digital wallet instead, with verifiable provenance and tamper-resistance \cite{schlattHarmonizingSensitiveData2023, coccoSelfSovereignIdentityBlockchain2024, barrosSovereignRxElectronicPrescription2024, pokharelModularThreeLayered2026}.

\textbf{Trust evaluation}: As prescriptions are often regulated by a state, it is best positioned to serve as registrar, particularly when eID is available. Since prescriptions for a patient can originate from several medical practitioners, a wallet-based model is reasonable, and would already be expected in pharmacy practice (\underline{Common-registry wallet}).

\textbf{Control evaluation}: Control over selective disclosure is warranted, as the subject should consent to sharing medical information with pharmacies. Similarly, it may be desirable to prevent medical practitioners from aggregating the subject's other prescriptions without consent, although a risk of over-prescription may preclude this. We do not view control over identifiers as justifiable: subject-managed pseudonyms would support unlinkability of the patient from the state registrar, but this tightly regulated sector likely desires linkability to investigate prescription malpractice (\underline{User-disclosed} or \underline{User-composed}).

\subsection{Human resource management (HRM)}

Systems that store employee information---such as compensation, tax documents, and job performance---concentrate sensitive personal data and are valuable targets for attackers \cite{kothapalliBlockchainSolutionsData2021}. SSI has been proposed to store this information in a digital wallet instead, mitigating this \cite{kothapalliBlockchainSolutionsData2021}. Others suggest SSI also could provide efficient verification of qualifications and references when onboarding an employee \cite{salahBlockchainApplicationsHuman2020}. We also suggest that the fragmentation of HRM records across systems creates difficulty maintaining a comprehensive history of personal employment, particularly when records can be erased after departure, and a digital wallet could be used to aggregate this sensitive information.

\textbf{Trust evaluation}: For tax purposes, a legal identifier is most suitable for identification, making a state registry the natural registrar for HRM. Collecting credentials from multiple sources would require a wallet-based approach (\underline{Common-registry wallet}).

\textbf{Control evaluation}: HRM data should be disclosed to other employers only with the subject's consent. Additionally, the aggregation of sensitive credentials from past employers motivates control over the characterization of persona. But as this use case relies on a legal identifier, controlling the identifier lifecycle is unjustified (\underline{User-composed}).

\subsection{Metaverse} \label{extra:metaverse}

A metaverse incorporates aspects of the real world into an immersive virtual space using extended reality technologies \cite{wangSurveyMetaverseFundamentals2023}. One key characteristic of a metaverse is its system's independence and persistence, achieved by distributing responsibility for data storage, avatar management, and governance decisions for a virtual space \cite{ghirmaiSelfSovereignIdentityTrust2022, wangSurveyMetaverseFundamentals2023}. Avatars are also expected to be portable across virtual spaces, requiring agreement on identification and authentication \cite{wangSurveyMetaverseFundamentals2023}. SSI has been proposed to ensure these properties, enabling persistent avatars \cite{ghirmaiSelfSovereignIdentityTrust2022, wangSurveyMetaverseFundamentals2023, saiuSelfSovereignIdentityGovernance2026} and a subject-centric protocol for travel between virtual worlds \cite{labordeInterplayPolicyTechnology2023}.

\textbf{Trust evaluation}: The implication in literature is that no single operator manages a digital avatar and its identifiers across virtual worlds, motivating a rules-based, common identifier registry; however, avatar owners could still be willing to accept a federation of operators that recognize each other's avatars, despite the trust-averse context (\underline{Federated} or \underline{Common-registry wallet}).

\textbf{Control evaluation}: Since metaverse applications can include real-world (and potentially sensitive) attributes about the avatar owner, we view control over attribute disclosure and characterization of the avatar as justified. The user-administered model is also justifiable if participation in metaverses is important enough to their owners to prevent exclusion (\underline{User-composed} or \underline{User-administered}).

\end{document}